\documentclass[12pt,
aps,
floatfix,
letterpaper,
prx,
longbibliography,
singlecolumn,
reprint,
superscriptaddress]{revtex4-2}
\usepackage[up,bf,raggedright]{titlesec}

\usepackage[sectionbib]{bibunits}
\usepackage{siunitx}

\usepackage{newtxtext,newtxmath}
\usepackage{ulem}

\usepackage[colorlinks=true, linkcolor=blue]{hyperref}

\usepackage{lipsum}
\usepackage{amsfonts}
\usepackage{amsmath}
\usepackage{braket}
\usepackage{gensymb}
\usepackage{dsfont}
\usepackage[capitalize]{cleveref}

\usepackage{mathtools}
\usepackage{setspace}
\usepackage{float, array,multirow,graphicx}
\usepackage{siunitx}
\usepackage[section]{placeins}

\usepackage[utf8]{inputenc}

\begin{document}

\title[Silicon dioxide-based Josephson junctions in superconducting qubits]{Silicon dioxide-based Josephson junctions in superconducting qubits}
\author{Faranak Bahrami}
\affiliation{Princeton University, Department of Electrical and Computer Engineering, Princeton, NJ 08544, USA}
\author{Q. Rumman Rahman}
\affiliation{Princeton Quantum Initiative, Princeton University, Princeton, New Jersey 08540, USA}
\author{Apoorv Jindal}
\affiliation{Princeton University, Department of Electrical and Computer Engineering, Princeton, NJ 08544, USA}
\author{Arjan Singh}
\affiliation{Princeton University, Department of Electrical and Computer Engineering, Princeton, NJ 08544, USA}
\author{Matthew S. Ai}
\affiliation{Princeton Quantum Initiative, Princeton University, Princeton, New Jersey 08540, USA}
\author{Elizabeth Hedrick}
\affiliation{Princeton University, Department of Electrical and Computer Engineering, Princeton, NJ 08544, USA}
\author{Alexander M. Young}
\affiliation{Princeton Quantum Initiative, Princeton University, Princeton, New Jersey 08540, USA}
\author{Matthew P. Bland}
\affiliation{Princeton University, Department of Electrical and Computer Engineering, Princeton, NJ 08544, USA}
\author{Ambrose Yang}
\affiliation{Princeton University, Department of Electrical and Computer Engineering, Princeton, NJ 08544, USA}
\author{Ciro Salcedo}
\affiliation{Princeton Quantum Initiative, Princeton University, Princeton, New Jersey 08540, USA}
\author{Jocelyn Liu}
\affiliation{Princeton University, Department of Electrical and Computer Engineering, Princeton, NJ 08544, USA}
\author{Jui-Lin Niu}
\affiliation{Princeton University, Department of Electrical and Computer Engineering, Princeton, NJ 08544, USA}
\author{Alexander C. Pakpour-Tabrizi}
\affiliation{Princeton University, Department of Electrical and Computer Engineering, Princeton, NJ 08544, USA}
\author{Guangming Cheng}
\affiliation{Princeton University, Princeton Materials Institute, Princeton, NJ 08544, USA}
\author{Nan Yao}
\affiliation{Princeton University, Princeton Materials Institute, Princeton, NJ 08544, USA}
\author{Robert J. Cava}
\affiliation{Princeton University, Department of Chemistry, Princeton, NJ 08544, USA}
\author{Andrew A. Houck}\email{aahouck@princeton.edu}
\affiliation{Princeton University, Department of Electrical and Computer Engineering, Princeton, NJ 08544, USA}
\author{Nathalie P. de Leon}\email{npdeleon@princeton.edu}
\affiliation{Princeton University, Department of Electrical and Computer Engineering, Princeton, NJ 08544, USA}

\maketitle
\onecolumngrid

\textbf{
The Josephson junction employed in superconducting qubits has been almost exclusively fabricated with aluminum electrodes and aluminum oxide (Al$_{\boldsymbol 2}$O$_{\boldsymbol 3}$) tunnel barriers. However, it has been well-established that the amorphous native oxide of aluminum hosts two-level systems (TLSs) that pose a major challenge for scalable quantum processors based on superconducting qubits. Although average lifetimes and coherence times have gone up by an order of magnitude in recent years due to improvements in materials and fabrication, state-of-the-art qubits are still plagued by spectrally sparse, strongly coupled TLSs in the junction region, which can give rise to temporal fluctuations in qubit performance and dropouts at particular operating frequencies. Replacing aluminum oxide with an alternative dielectric that hosts fewer TLSs would enable operation of large-scale quantum processors. Here we replace the Al$_{\boldsymbol 2}$O$_{\boldsymbol 3}$ in the tunnel barrier and on the junction electrode surface with silicon dioxide (SiO$_{\boldsymbol 2}$), which exhibits 30 times lower dielectric loss than Al$_{\boldsymbol 2}$O$_{\boldsymbol 3}$. Transmons fabricated with tantalum capacitors and aluminum/silicon-oxide junctions achieve millisecond-scale lifetimes and coherence times, with a maximum lifetime of 3.4~ms (quality factor $\boldsymbol{ Q = 2.8 \times 10^{7} }$) and a maximum Hahn-echo coherence time of 1.6~ms. The average quality factor is $\boldsymbol{ 1.5 \times 10^{7} }$ across twelve measured qubits, with the best qubit attaining an average quality factor of $\boldsymbol{ 2.1 \times 10^{7} }$. Comparative TLS spectroscopy reveals lower spectral densities of strongly coupled TLSs in SiO$_{\boldsymbol 2}$ junctions. These population differences give rise to better temporal stability of transmons that incorporate SiO$_{\boldsymbol 2}$-based junctions. The integration of SiO$_{\boldsymbol 2}$ as the dielectric layer in the junction is compatible with current fabrication methods used to make superconducting processors, potentially enabling rapid translation to scale.}


Mid-scale superconducting qubit processors have recently shown remarkable advancements in quantum error correction~\cite {Acharya2025, krinner2022realizing, Gong2021Experimental, sivak2023realtime, ofek2016extending, eickbusch_resolving_2026}. The logical error rate in these processors is dominated by single-qubit errors, suggesting that enhancing lifetimes and coherence times will reduce the logical error rate~\cite{Acharya2025}. Materials and fabrication improvements over the past several years have increased the lifetimes and coherence times of superconducting qubits by an order of magnitude~\cite{place2021new, Bland2025, Olszewski2026, acharya2026ultra, High_fidelity2026}. These improvements have largely focused on mitigating dielectric loss in the capacitor pads, and have recently achieved time-averaged quality factors up to $2.3 \times 10^{7}$ \cite{High_fidelity2026}. However, these qubits still experience significant temporal fluctuations in their lifetimes and coherence times. These temporal fluctuations are primarily caused by strongly coupled two-level system (TLS) defects, which also have been implicated in correlated errors that limit quantum error correction performance~\cite{eickbusch_resolving_2026}. These defects couple to the qubit's electric field, which is strongest near the Josephson junction \cite{lisenfeld2026mapping, bilmes2022probing, cho2023simulating}. Therefore, a natural strategy to improve the temporal stability and performance of superconducting qubits is to reduce the density of strongly coupled TLSs near the junctions~\cite{wolff2026structural, Hedrick2026, yang_real-time_2026} by changing the fabrication scheme~\cite{trilayer_Nb_2024, banerjee_shadow2026, Elimination_epitaxial2006} or constituent materials~\cite{wang2025allnitride, verma2026nitride, honda2026sidewall, park2026all}.

Comparing the loss tangent of amorphous Al$_2$O$_{3}$ ($\tan \delta_{\mathrm{Al_{\mathrm{2}}O_{\mathrm{3}}}} \sim 10^{-3}$) with that of sapphire ($\tan \delta_{\mathrm{Sapph}} \lesssim 10^{-7}$) suggests that the TLS loss can be reduced by orders of magnitude by replacing the junction oxide. However, achieving fully coherent epitaxy and highly crystalline dielectric layers would require dramatic modifications to the qubit fabrication process, and there exist better dielectric candidates available for junction deposition that could be more readily translated to scale. Such alternative junction material stacks have been largely unexplored, despite the availability of several materials known to have lower dielectric loss than Al$_2$O$_{3}$ \cite{Hedrick2026, Bland2025, crowley2023disentagling, ganjam2024surpassing, defrance_characterization_2024, wang_rhenium_2026}. For example, a systematic comparison between Al$_2$O$_{3}$ and SiO$_{2}$ suggests that the dielectric loss of SiO$_{2}$ is 30 times less than that of Al$_2$O$_{3}$ \cite{Bland2025, Hedrick2026, ganjam2024surpassing}. We measure resonators coated in SiO$_{2}$ deposited via electron beam evaporation in ultra-high vacuum (UHV), ultra-high purity conditions, and we indeed observe a surface loss tangent that is consistent with what was previously reported for SiO$_{2}$ grown in ambient conditions~\cite{Bland2025}. Therefore, replacing the junction dielectric with SiO$_2$ could substantially reduce the losses due to strongly coupled TLSs. 

Here we change the dielectric in the tunnel barrier and on the surface of the junction electrodes from Al$_2$O$_{3}$ to SiO$_{2}$ by evaporating SiO$_{2}$ on the aluminum leads of the Josephson junction. We confirm the replacement of Al$_2$O$_{3}$ with SiO$_{2}$ in the tunnel barrier and at the electrode surfaces by transmission electron microscopy (TEM) and X-ray photoelectron spectroscopy (XPS). This new junction material stack has similar DC transport properties to Al$_2$O$_{3}$-based junctions. We then incorporate SiO$_{2}$-based junctions in transmons with tantalum capacitors on high-purity silicon substrates, and we demonstrate device performance comparable to the state of the art. We achieve an average quality factor of $1.5 \times 10^{7}$ across twelve qubits, with a maximum time-averaged quality factor of $2.1 \times 10^{7}$. These qubits have an average lifetime and Hahn-echo coherence time of $0.86$~ms and $0.53$~ms respectively, with a maximum lifetime and coherence time of $3.4$~ms and $1.6$~ms, respectively. We perform TLS swap spectroscopy on flux-tunable qubits~\cite{Klimov2018fluctuations, colao_zanuz2025mitigating} and observe different TLS densities in Al$_2$O$_{3}$ junctions compared to SiO$_{2}$ junctions. The reduction in TLS population in SiO$_{2}$ junctions leads to improved temporal stability of transmon qubits. This new Josephson junction only requires minimal changes to standard transmon fabrication processes; therefore, SiO$_{2}$ can be readily integrated in the fabrication of large-scale superconducting processors. 

\begin{figure}[h]
   \centering
  \includegraphics[width=1\textwidth]{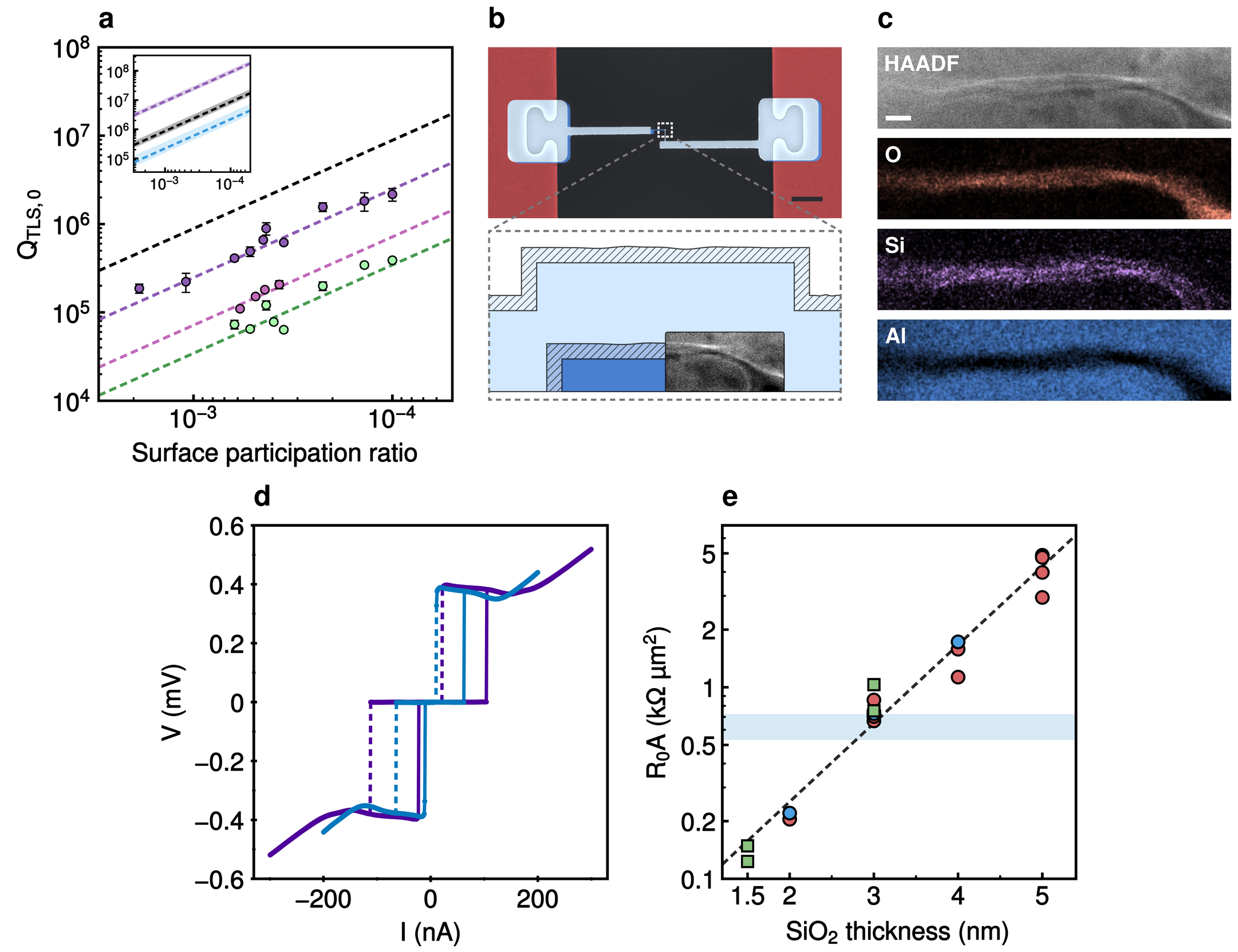}
  \caption{\textbf{SiO$_{2}$ Josephson Junction}:
  (a) Linear absorption due to TLSs ($Q_{\mathrm{TLS},0}$) of Ta-on-Si resonators with 14~nm of SiO$_{2}$ evaporated in a UHV chamber (purple), PECVD in an HV chamber (pink), and Ta$_{2}$O$_{5}$ in a UHV chamber (green)~\cite{High_fidelity2026} on the metal-air and substrate-air interfaces \cite{crowley2023disentagling}. Fitted loss tangents are shown with dashed lines with the same color scheme, including a control loss tangent of Ta-on-Si resonators with no additional deposited material (black)~\cite{Bland2025}. Inset: the isolated surface loss rescaled to 2.5~nm thickness of SiO$_{2}$ (purple), Ta$_{2}$O$_{5}$ (black), and Al$_2$O$_{3}$ (blue) shows the surface loss for SiO$_{2}$ is eight and 30 times lower than that for Ta$_{2}$O$_{5}$ and Al$_2$O$_{3}$, respectively. The reported uncertainty in the surface loss represents the standard deviation of the fit, shown as shaded regions. 
  (b) False-colored scanning electron microscopy (SEM) image of the SiO$_{2}$ dielectric layer on the top Al electrode (light blue) and bottom Al electrode (dark blue) on Ta capacitor pads (red). Cartoon depicts a magnified cross section of the tunnel barrier in the junction overlaid with a high-angle annular dark-field (HAADF) image of the junction. The black scale bar represents 10~\unit{\micro\meter}.
  (c) Energy dispersive X-ray spectroscopy with transmission electron microscopy (EDS-TEM) shows the presence of silicon and oxygen atoms and the absence of Al in the tunnel barrier. The white scale bar represents 5~nm.
  (d) DC voltage as a function of applied current for an Al$_2$O$_{3}$ junction (blue) and SiO$_{2}$ junction (purple). The critical current ($I_{\mathrm{c}}$) is 62~nA for the Al$_2$O$_{3}$ junction and 105~nA for the SiO$_2$ junction. 
  (e) The product of low-voltage bias junction resistance $R_0$ and junction area $A$ as a function of deposited SiO$_2$ thickness. We plot $R_0 A$ to compare junctions of different overlap areas. Data points are taken at room temperature (red), 1.5~K (blue), and from qubit devices at room temperature (green). The data points are fit to an exponential $r_0\exp{(2\kappa x)}$ (dashed line), where $r_0=(39\pm7)$~\unit{\ohm\micro\meter\squared}, $2\kappa=(0.94\pm0.06)$~\unit{\per\nano\meter}, and $x$ is the SiO$_{2}$ thickness. The light blue band represents corresponding values of Al$_{2}$O$_{3}$ tunnel junctions. The reported uncertainties in the fitting parameters represent the standard deviation of the fit.
  }
   \label{fig1:T1}
\end{figure}

Previous measurements of tantalum-on-silicon (Ta-on-Si) resonators and qubits indicate that the thermal oxide of silicon may serve as a low-loss dielectric ($\tan \delta \sim10^{-5}$)~\cite{Bland2025}. We evaluate the potential suitability of SiO$_{2}$ as a tunnel barrier by first depositing SiO$_{2}$ on top of co-planar waveguide and lumped element resonators (Supplementary Information). We use two methods for SiO$_{2}$ deposition: electron beam evaporation in a UHV chamber (Plassys) that is used for aluminum deposition during junction fabrication, and plasma-enhanced chemical vapor deposition (PECVD). We perform temperature- and power-dependent measurements of the internal quality factor of 14 resonators with different geometries in order to extract the dielectric loss arising from TLSs~\cite{crowley2023disentagling}. The TLS-related surface loss tangent is $\tan \delta_{\mathrm{SiO_{2}, UHV}} = (4.1 \pm 0.2)\times 10^{-3}$ for 14~nm of SiO$_{2}$ deposited by UHV electron beam evaporation and $\tan\delta_{\mathrm{SiO_{2}, HV}} = (1.4 \pm 0.1)\times 10^{-2}$ for the same thickness of oxide deposited by PECVD (Fig.~\ref{fig1:T1}a). We observe a higher intensity carbon peak (C1s) in the XPS spectra of PECVD-deposited films compared to UHV-evaporated films, suggesting that hydrocarbons are contributing additional loss in PECVD-deposited SiO$_{2}$ (Supplementary Information). Based on these measurements we estimate that the surface loss per nanometer of electron beam evaporated SiO$_{2}$ is 30 times lower than that of Al$_2$O$_3$~\cite{Hedrick2026} (Supplementary Information).

We fabricate Josephson junctions by shadow evaporation of Al and SiO$_{2}$ in the same chamber. After defining a polymer mask with electron beam lithography, we perform angled evaporation of Al and then evaporate SiO$_{2}$ at the same angle without breaking vacuum. We then flow oxygen in a separate chamber to remove pinholes in the SiO$_{2}$ (Methods). We repeat the same procedure for the second Al electrode at a second angle, encapsulating the top of the electrodes with a SiO$_{2}$ layer. We confirm with TEM that the Al$_2$O$_{3}$ dielectric layer in the tunnel barrier is replaced by SiO$_{2}$ (Fig.~\ref{fig1:T1}b, c). We also observe in XPS that the peak corresponding to Al$_2$O$_{3}$ is significantly reduced (Supplementary Information). We attribute the residual Al$_2$O$_{3}$ peak to the interface layer between the metal and the oxide, where aluminum atoms bind to oxygen atoms in the SiO$_{2}$ layer.

We measure the DC transport properties of Josephson junctions with both Al$_2$O$_3$ and SiO$_2$ barriers with a current-biased measurement at $\sim 10$~mK. Both junctions are designed for a nominal overlap area of 550~nm $\times$ 550~nm. We observe a critical current ($I_{\mathrm{c}}$) of 62~nA for the Al$_2$O$_3$ junction and 105~nA for the SiO$_2$ junction, corresponding to a critical current density ($J_{\mathrm{c}}$) of 205~\unit{\nano\ampere\per\micro\meter\squared} and 347~\unit{\nano\ampere\per\micro\meter\squared}, respectively (Fig.~\ref{fig1:T1}d). Since these values are similar, minimal geometric modifications are needed to fabricate transmons with a SiO$_2$ junction to achieve similar Josephson energy ($E_{\mathrm{J}}$) and qubit frequencies as in Al$_{2}$O$_{3}$ junctions. We also measure the dependence of junction resistance ($R_{\mathrm{0}}$) at low-voltage bias on deposited SiO$_2$ thickness (Fig.~\ref{fig1:T1}e). We observe that $R_0A$ scales exponentially with thickness; however, this exponential dependence is weak, with characteristic decay length $2\kappa \simeq 0.94$~\unit{\per\nano\meter}. We characterize the current-voltage relationship of these junctions at high-voltage bias above the superconducting transition temperature ($T_\mathrm{c}$) of the Al electrodes using a Simmons-type tunneling model~\cite{simmons_1963, tsu-esaki_tunneling_1973}. We observe an increase in the apparent potential barrier height with increasing deposited SiO$_2$ thickness, which may arise from heterogeneity in the barrier throughout its thickness (Supplementary Information).

\begin{figure}[h]
   \centering
  \includegraphics[width=1\textwidth]{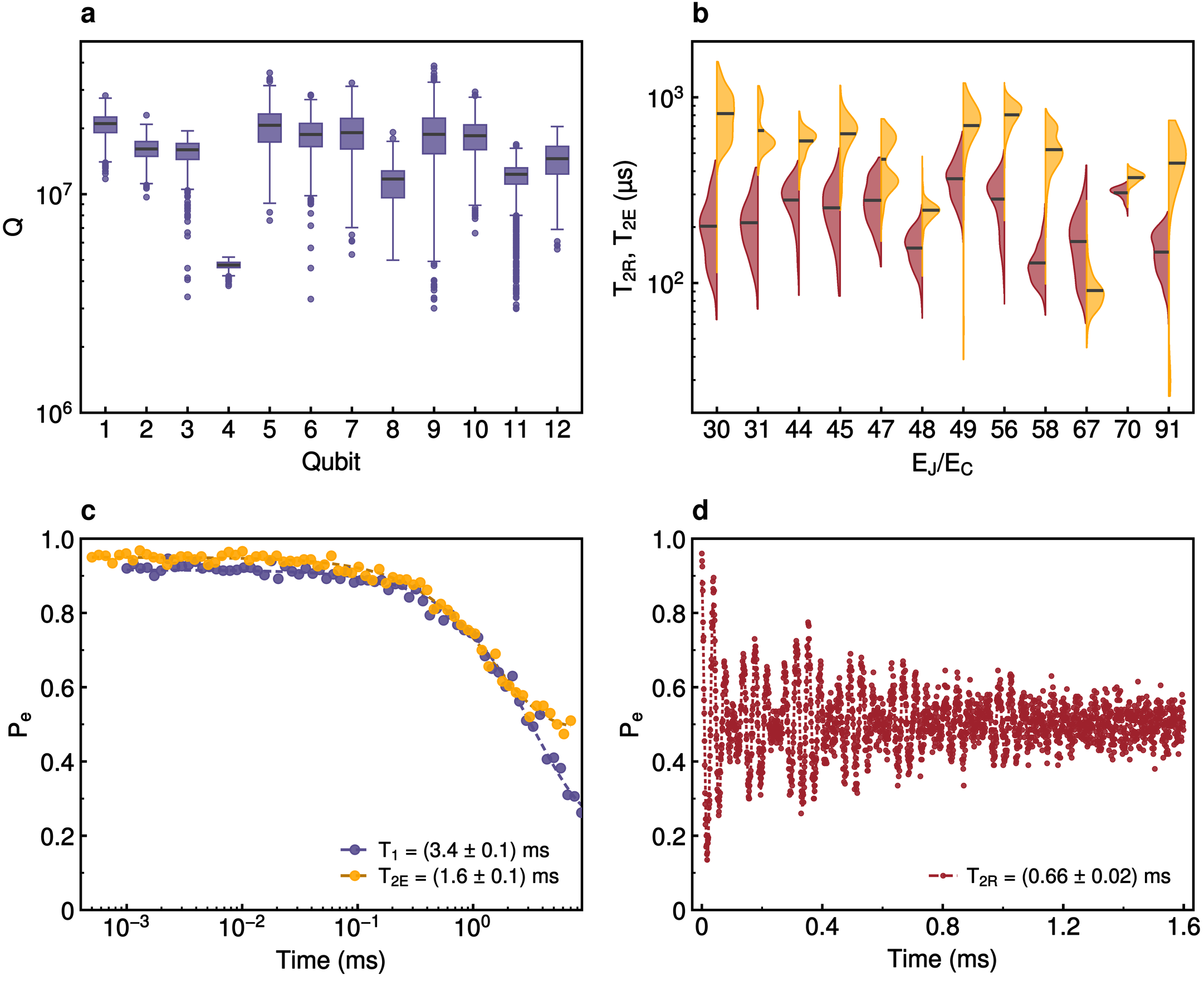}
  \caption{\textbf{Lifetimes and Coherence Times in SiO$_{2}$ Josephson Junction Transmons}:
    (a) Box-and-whisker plots of repeated measurements of transmon quality factors ($Q$) across twelve qubits with SiO$_{2}$ junctions. Black line indicates the median, the bottom and top of the box indicate the first and third quartiles,  the whiskers indicate the extrema within $1.5 \times \text{interquartile range}$, and dots are outliers. The qubits are indexed as in Extended Data Table~\ref{table:T1s_T2s_Q}.  
    (b) Distributions of $T_{2\mathrm{R}}$ (red) and $T_{2\mathrm{E}}$ (orange) for 12 qubits with SiO$_{2}$ junctions, indexed by $E_{\mathrm{J}}/E_{\mathrm{C}}$. The split violin plot shows the distribution of $T_{2\mathrm{R}}$ and $T_{2\mathrm{E}}$ with mean values indicated on the distributions by solid black lines. Across all devices, the mean values of $T_{2\mathrm{R}}$ and $T_{2\mathrm{E}}$ are 0.23~ms and 0.53~ms, respectively. Both $T_{2\mathrm{R}}$ and $T_{2\mathrm{E}}$ are independent of $E_{\mathrm{J}}/E_{\mathrm{C}}$.
    (c) Qubit population as a function of time delay for a population relaxation measurement corresponding to $T_1$ of $(3.4\pm0.1)$~ms (purple) and for a coherence measurement corresponding to $T_{2\mathrm{E}}$ of $(1.6\pm0.1)$~ms (orange) for a Ta-on-Si transmon with a SiO$_{2}$ junction, with corresponding quality factor $(2.8\pm 0.1) \times 10^{7}$. Traces are measured on Q$_1$ (Extended Data Table~\ref{table:T1s_T2s_Q}). The uncertainties in $T_1$ and $T_{2\mathrm{E}}$ represent the standard deviation of the fit.
    (d) Qubit population as a function of time delay for a Ramsey coherence sequence showing a maximum $T_{2\mathrm{R}}$ of $(0.66\pm0.02)$~ms for a Ta-on-Si transmon with a SiO$_{2}$ junction. Trace is measured on Q$_3$ (Extended Data Table~\ref{table:T1s_T2s_Q}) with $E_{\mathrm{J}}/E_{\mathrm{C}}=49$. The uncertainty in $T_{2\mathrm{R}}$ represents the standard deviation of the fit.
  }

   \label{fig2:stat}
\end{figure}

The junction fabrication process is translatable to qubit fabrication because it utilizes the same shadow evaporation procedure. We fabricate capacitors and readout resonators from tantalum films on high-purity silicon, as described previously~\cite{Bland2025, High_fidelity2026}. We then fabricate Al-SiO$_{2}$-Al junctions on them as described above. Previous measurements~\cite{Bland2025,Hedrick2026} indicate that the junction leads contribute less than 20\% of the total relaxation rate in Ta-on-Si qubits. Therefore, we expect the replacement of the junction oxide with SiO$_{2}$ to have minimal impact on the average qubit relaxation rate and decoherence. Across twelve Ta-on-Si transmons with Al-SiO$_{2}$-Al junctions, we observe an average lifetime ($T_1$) of 0.86~ms (quality factor $Q$ of $1.5 \times 10^7$), Ramsey coherence time ($T_{2\mathrm{R}}$) of 0.23~ms, and Hahn-echo coherence time ($T_{2\mathrm{E}}$) of 0.53~ms, consistent with the performance of Ta-on-Si transmons with conventional Al$_{2}$O$_{3}$ junctions (Fig.~\ref{fig2:stat}a, b, Table~\ref{table:T1s_T2s_Q}). We observe no dependence of Ramsey coherence times on the ratio of Josephson energy to charging energy ($E_{\mathrm{J}}/E_{\mathrm{C}}$), which ranges from 30 to 90 (Fig.~\ref{fig2:stat}b). These qubits also exhibit maximum $T_1$ of $3.4$~ms ($Q = 2.8 \times 10^{7}$), $T_{2\mathrm{R}}$ of $0.66$~ms, and $T_{2\mathrm{E}}$ of $1.6$~ms (Fig.~\ref{fig2:stat}c, d).

\begin{figure}[h]
   \centering
  \includegraphics[width=1\textwidth]{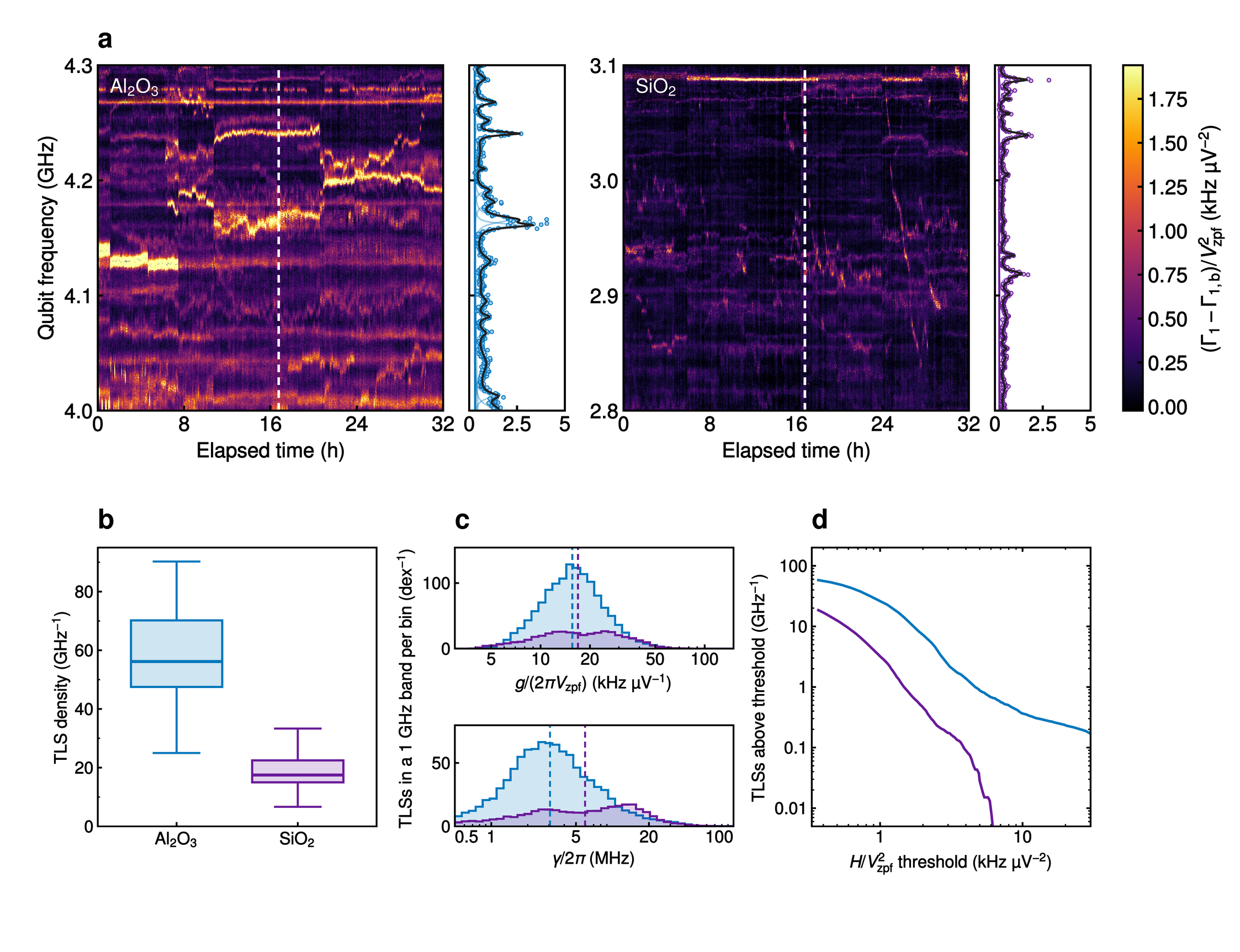}
  \caption{\textbf{TLS Spectroscopy with Flux-Tunable Transmons}:
  (a) Time-resolved relaxation spectra of qubits with Al$_2$O$_3$ and SiO$_2$ junctions, shown as the measured relaxation rate after subtracting the fitted background and normalizing by $V_{\mathrm{zpf}}^2$. White dashed lines mark the spectra shown alongside each map. Colored points are measured rates, black curves are the aggregate Lorentzian fits, and faint colored curves show individual resonances. 
  (b) Distributions of resolved TLS density across spectra for qubits with Al$_2$O$_3$ junctions (blue) and SiO$_2$ junctions (purple). The mean density is 3.1-fold lower for SiO$_2$ than in Al$_2$O$_3$  (18.6 versus 58.1~TLSs/GHz). Boxes show the interquartile range, horizontal lines indicate medians, and whiskers extend to the most extreme values within 1.5 interquartile ranges of the box; outliers are not displayed.
  (c) Distributions of normalized qubit--TLS coupling, $g/(2\pi V_{\mathrm{zpf}})$, and effective half-width, $\gamma/(2\pi)$, for Al$_2$O$_3$ (blue) and SiO$_2$ (purple). Histograms show TLS density per logarithmic interval, and dashed lines indicate medians. Fits at the lower linewidth bound are excluded from both distributions.
  (d) Mean resolved TLS density above a variable normalized Lorentzian-height threshold, $H/V_{\mathrm{zpf}}^2$, for Al$_2$O$_3$ (blue) and SiO$_2$ (purple). Panels (b) and (c) only include resonances above the common Lorentzian-height threshold $H/V_{\mathrm{zpf}}^2 \geq 0.37$~%
  \unit{\kilo\hertz\per\micro\volt\squared}.
  }
   \label{fig3:TLS_FT}
\end{figure}

We perform TLS swap spectroscopy on flux-tunable transmons~\cite{barends2013coherent, Klimov2018fluctuations, lisenfeld2019electric, colao_zanuz2025mitigating, weeden2026statistics, daum2026parasitic, bilmes2021quantum}. We retain the same capacitor geometry as the fixed-frequency transmons, add a second Josephson junction to form a symmetric SQUID loop, and introduce a flux-bias line patterned from the ground plane (Supplementary Information). We measure five qubits to compare TLS populations, two with Al$_2$O$_3$ junctions and three with SiO$_2$ junctions. We repeatedly sweep each qubit's frequency, measuring the relaxation rate, $\Gamma_1=1/T_1$, as a function of frequency and time. Resonant coupling to TLSs produces local enhancements in $\Gamma_1$, visible as bright streaks in the relaxation maps (Fig.~\ref{fig3:TLS_FT}a). Qubits with Al$_2$O$_3$ junctions exhibit densely distributed TLS resonances, whereas qubits with SiO$_2$ junctions show sparser features with smaller impact on $\Gamma_1$. Individual TLSs also drift in frequency and undergo abrupt jumps over time, consistent with TLS spectral diffusion that has been observed previously~\cite{Klimov2018fluctuations}.

To quantify the differences in TLS populations between qubits with Al$_2$O$_3$ and SiO$_2$ junctions, we model each relaxation spectrum as a sum of Lorentzian resonances and a frequency-independent background~\cite{barends2013coherent, yang_real-time_2026}. The five qubits probe different frequency bands in the range of 2--5~\unit{\giga\hertz} and therefore have different zero-point voltages, $V_{\mathrm{zpf}}$. In the harmonic approximation, $V_{\mathrm{zpf}}=\sqrt{h\kern-1ptf/(2C)}$, where $f$ is the qubit frequency and $C$ is the qubit capacitance. The electric-dipole coupling $g$ between the qubit and a TLS is
\begin{equation}
    g = \frac{p_{\mathrm{eff}}}{\hbar}\, \eta V_{\mathrm{zpf}},
\end{equation}
where $p_{\mathrm{eff}}$ is the effective TLS transition dipole moment projected along the local electric field, and $\eta$ is the local electric field per volt. We therefore normalize the qubit--TLS coupling, $g/(2\pi)$, by $V_{\mathrm{zpf}}$ and the Lorentzian peak height by $V_{\mathrm{zpf}}^2$ to remove the dependence on the qubit voltage scale. To account for differences in sensitivity to weak TLS resonances arising from different average qubit lifetimes, we restrict the comparison to resonances with normalized peak heights $\geq 0.37$~ \unit{\kilo\hertz\per\micro\volt\squared} (Supplementary Information). For the following comparisons, we combine measurements from all five qubits, assigning equal weight to each qubit within its junction type.

The SiO$_2$ junction qubits have a mean resolved TLS density of 18.6~TLSs/\unit{\giga\hertz}, compared with 58.1~TLSs/\unit{\giga\hertz} for Al$_2$O$_3$ junction qubits, a 3.1-fold reduction (Fig.~\ref{fig3:TLS_FT}b). This reduction is consistent across the measured qubits: each SiO$_2$ junction qubit has a lower mean TLS density than each Al$_2$O$_3$ junction qubit. As the qubits share the same nominal material stack apart from the junction barrier and electrode surface oxides, their different TLS densities suggest that the observed TLSs arise predominantly from these junction-associated oxides.

The reduction in density is accompanied by a modest increase in the mean coupling rate, $g/(2\pi V_{\mathrm{zpf}})$, from 17.1~\unit{\kilo\hertz\per\micro\volt} for Al$_2$O$_3$ junction qubits to 19.8~\unit{\kilo\hertz\per\micro\volt} for SiO$_2$ junction qubits (Fig.~\ref{fig3:TLS_FT}c). The mean effective half-width, $\gamma/(2\pi)$, increases from 4.7~MHz in Al$_2$O$_3$ to 8.6~MHz in SiO$_2$. We note that for two out of the three SiO$_2$ qubits included in this comparison, adjacent fixed-frequency witness qubits on the same chip exhibit $T_{2\mathrm{E}}/T_1\simeq0.1\mbox{\textendash}\kern1pt0.6$, whereas witnesses for the third exhibit $T_{2\mathrm{E}}/T_1\simeq1.2$ (Supplementary Information). This third qubit has a mean coupling of 10.8~\unit{\kilo\hertz\per\micro\volt} and a mean effective half-width of 2.5~MHz, both lower than the combined SiO$_2$ averages. These differences, together with the witness-qubit measurements, suggest that fabrication variability, for example in the background gases during deposition, may contribute to variation in TLS properties~\cite{High_fidelity2026}. Separate TLS spectroscopy measurements on fixed-frequency transmons also reveal a lower resolved TLS density for SiO$_2$ junctions, with comparable coupling strengths and linewidths between the two junction types (Supplementary Information). 

To compare TLSs that produce large resonant enhancements in qubit relaxation, we calculate the density of observed TLSs above a Lorentzian-height threshold for the aggregate datasets (Fig.~\ref{fig3:TLS_FT}d). Raising this threshold selects TLSs that produce larger peak excess relaxation rates. Above a threshold of 1~\unit{\kilo\hertz\per\micro\volt\squared}, the mean density is 3.2~TLSs/\unit{\giga\hertz} for SiO$_2$, compared with 26.4~TLSs/\unit{\giga\hertz} for Al$_2$O$_3$, an 8.2-fold reduction. At a threshold of 2~\unit{\kilo\hertz\per\micro\volt\squared}, the reduction increases to approximately 16-fold. SiO$_2$ junction qubits thus feature fewer TLSs overall and exhibit a more pronounced reduction of the TLSs with the largest impact on qubit relaxation. Similarly, other metrics that capture the reduced fluctuations in the relaxation rate consistently show greater stability for qubits with SiO$_2$ junctions (Supplementary Information).

\begin{figure}[h]
   \centering
  \includegraphics[width=1\textwidth]{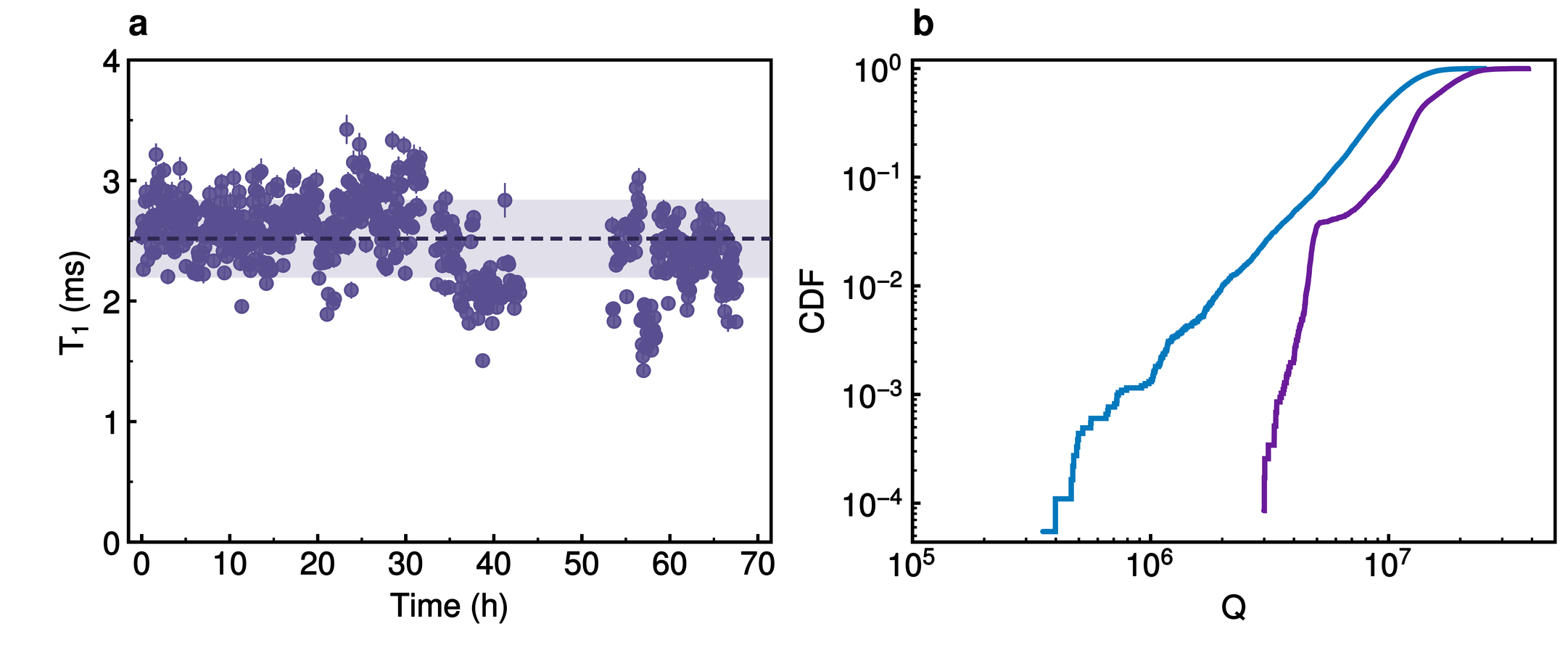}
  \caption{\textbf{Improved Qubit Stability}:
  (a) Energy relaxation time ($T_1$) of Q$_1$ (Extended Data Table~\ref{table:T1s_T2s_Q}), measured repeatedly over 57~h. The approximately 11~h gap in acquisition was caused by a Windows update on the measurement computer. Error bars are the fit uncertainties of individual measurements. The dashed line marks the mean $T_1 = 2.52$~ms, and the shaded band spans $\pm1$ standard deviation.
  (b) Cumulative distribution function (CDF) of quality factors measured repeatedly over time for 51 Al$_2$O$_{3}$ junction transmons (blue) \cite{Bland2025} and 12 SiO$_2$ junction transmons (purple). The SiO$_2$ junction qubits display a notably tighter distribution with no measured quality factors less than $2.99 \times 10^6$.
  }
   \label{fig4:QubitDistr}
\end{figure}

The reduced density of strongly coupled TLSs leads to greater temporal stability of the performance of fixed-frequency qubits. A representative fixed-frequency device (Q1) with a mean $T_1$ of 2.52~ms interrogated over 57 hours shows a tight clustering of $T_1$ values around the mean, with most $T_1$ values above 2~ms (Fig.~\ref{fig4:QubitDistr}a). Across 12 fixed-frequency Ta-on-Si qubits with SiO$_2$ junctions, we repeatedly measure the $T_1$ of each qubit for at least 24 hours. We compare the pooled cumulative distribution function (CDF) of their quality factors with that of 51 Al$_2$O$_3$ junction qubits from Ref.~\cite{Bland2025} (Fig.~\ref{fig4:QubitDistr}b). The SiO$_{2}$ junction qubits show a narrower distribution in the quality factor compared to Al$_{2}$O$_{3}$ junction qubits. To quantify temporal variability, we divide each qubit's interquartile range by its mean quality factor and average this quantity across qubits. The resulting values are 23\% for SiO$_2$ and 32\% for Al$_2$O$_3$. The differences are more striking in the low-$Q$ tails of the distributions. Specifically, the quality factor of SiO$_2$ junction qubits remains above $2.99\times 10^6$ across all devices and all times, whereas Al$_2$O$_3$ junctions exhibit excursions below this value 2.4\% of the time, and the tail of their distribution extends down to $3.5\times10^5$ (Supplementary Information).


The fabrication methods outlined here are highly compatible with existing fabrication techniques for superconducting quantum processors, as they merely require replacing the aluminum oxidation step with a SiO$_2$ evaporation step in the same chamber, potentially enabling rapid translation to scale. Furthermore, here we have shown that the replacement of Al$_2$O$_3$ with SiO$_2$ yields lower densities of strongly coupled TLSs, leading to improved qubit stability, with considerably suppressed low-$Q$ tails. Such tails may be responsible for the dominant errors that affect logical error rates in large scale processors, including correlated errors that limit stability~\cite{eickbusch_resolving_2026}. A natural avenue for future work is to interrogate these new junctions under the application of a global electric field to elucidate the physical properties and locations of the TLSs \cite{lisenfeld2019electric, lisenfeld2023enhancing, lisenfeld2026mapping}. Notably, the losses in SiO$_2$ depend on the deposition technique, indicating a potential route to optimizing SiO$_2$ deposition to further remove TLSs.

More broadly, the use of deposited junction dielectric not only opens the door to exploring other dielectric candidates, but also eliminates the constraint of relying on the oxidation of the metal electrode and therefore allows for the utilization of alternative metals. Implementing a larger range of materials may enable junctions that are more robust to post-processing such as thermal annealing and aggressive chemical treatment to remove contaminants, as well as coherent hetero-epitaxy to improve the crystallinity of the tunnel barrier and eliminate TLSs.

\bibliography{bib}

\textbf{Data availability:}
The data that support the findings of this study are available from the corresponding author upon reasonable request.

\textbf{Code availability:}
The code related to the data analysis of this study is available from the corresponding author upon reasonable request.

\textbf{Correspondence and requests for materials} should be addressed to N. P. de Leon and A. A. Houck.

\begin{acknowledgments}
We gratefully acknowledge helpful conversations with Michel Devoret, Alex Opremcak, Alex Bilmes, George Sterling, Lev Ioffe, Lara Faoro, Valla Fatemi, Jeff Thompson, Andrew Osborne, and Bert Harrop. This work was primarily supported by the U.S. National Science Foundation through the Quantum Leap Challenge Institute for Manufacturable and Resilient superconducting Quantum Information Systems (MARQUIS) under award no. OSI-2553633, and by the Air Force Office of Scientific Research under award no. FA9550-25-1-0172. Work on flux-tunable qubits was partially supported by Google Quantum AI. M.P.B., J.L., E.H., and A.M.Y. were also supported by the National Science Foundation Graduate Research Fellowship Program (NSF GRFP) under grant number DGE-2444107. M.S.A. was also supported by an appointment to the Department of Defense (DOD) Research Participation Program administered by the Oak Ridge Institute for Science and Education (ORISE) through an interagency agreement between the U.S. Department of Energy (DOE) and the DOD. ORISE is managed by ORAU under DOE contract number DE-SC0014664. The authors acknowledge the use of Princeton’s Imaging and Analysis Center (IAC), which is partially supported by the Princeton Center for Complex Materials (PCCM), a National Science Foundation (NSF) Materials Research Science and Engineering Center (MRSEC; DMR-2614599), as well as the Princeton Micro/Nano Fabrication Laboratory. We also acknowledge MIT Lincoln Labs for supplying a traveling wave parametric amplifier. All opinions expressed in this paper are the authors' and do not necessarily reflect the policies and views of DOD, DOE, or ORAU/ORISE.

Princeton University Professor Nathalie de Leon is a Senior Staff Research Scientist with Google Quantum AI. Due to her income from Google, Princeton University has a management plan in place to mitigate a potential conflict of interest that could affect the design, conduct, and reporting of this research. Her academic group also has a sponsored research contract with Google Quantum AI. 

Princeton University Professor Andrew Houck was also a consultant for Quantum Circuits Incorporated (QCI)/DWave. Due to his income from QCI/DWave, Princeton University has a management plan in place to mitigate a potential conflict of interest that could affect the design, conduct and reporting of this research.

\textbf{Author Contributions}: 
N.P.d.L. and F.B. conceived of the SiO$_{2}$ Josephson junction and fabrication procedure. F.B. developed the SiO$_{2}$ Josephson junction fabrication procedure, fabricated the devices, conducted device characterizations, measurements, and analysis. Q.R.R. conducted the TLS spectroscopy measurements. Q.R.R. and C.S. analyzed the TLS spectroscopy data. A.J. and A.S. performed DC transport measurements and analyzed the data. M.S.A. designed the flux-tunable transmon device. M.S.A., Q.R.R., and E.H. fabricated and measured the flux-tunable transmon devices. F.B., A.M.Y., and A.Y. performed TLS spectroscopy on fixed-frequency transmons and analyzed the data. M.P.B., J.L., and J.L.N. helped with device fabrication and cryogenic measurements. G.C. and N.Y. performed TEM measurements. N.P.d.L., A.A.H., and R.J.C. supervised the project. N.P.d.L. and A.A.H. designed the experiments and analyzed data. F.B., Q.R.R., A.M.Y, A.Y., M.P.B., A.A.H., and N.P.d.L. wrote the manuscript, with input from all authors.

\end{acknowledgments}

\setcounter{figure}{0}
\renewcommand{\thetable}{\textbf{\arabic{table}}}%

\renewcommand{\figurename}{\textbf{Extended Data Fig.}}

\renewcommand{\thefigure}{\textbf{\arabic{figure}}}%
\clearpage

\section{Methods} 
\label{Methods}

We deposit $\alpha$-Ta on 4 inch high-purity Si wafers from Siegert Wafer GmbH similar to what is reported in Ref.~\cite{Bland2025}. We first clean each wafer in a piranha solution (2:1  H$_{2}$SO$_{4}$:H$_{2}$O$_{2}$) for 20~minutes, followed by three rinses in deionized (DI) water. Then we remove the surface silicon oxide with 4.9\% HF for two to three minutes, followed by three consecutive rinses in DI water. The Si wafer is then transferred to the loadlock of a UHV DC-magnetron sputtering system (AJA Orion 8) within 15~minutes of the HF step to avoid oxide regrowth. Similar to Ref.~\cite{Bland2025}, the deposition procedure includes a gettering step at room temperature with 300~W of DC sputtering power and 3~mTorr of argon pressure for 500--1000~s while the sample shutter is closed. Then the Si wafer is heated to 650~\unit{\degreeCelsius} for 20 minutes to degas the chamber and holder and to remove any residual hydrocarbons from the surface of the wafer. The Ta deposition occurs at 650~\unit{\degreeCelsius} at a rate of  0.3~nm/s for 750 seconds, with 300~W of DC sputtering power and 3~mTorr of argon pressure. We optimize the film thickness to be around 200~nm. 

We then spin photoresist (AZ1518) on the surface of the wafer to protect the film prior to dicing. The photoresist is removed using Remover PG for an hour at 80~\unit{\degreeCelsius} on a hot plate, then sonicated in consecutive beakers of acetone and 2-propanol, and then dried with N$_{2}$ gas. The clean Ta-on-Si pieces undergo a hexamethyldisilazane (HMDS) vapor step at 148~\unit{\degreeCelsius} to promote surface adhesion. AZ1518 photoresist is then spun on the wafer at 4000~rpm for $40$ seconds with a 1000~rpm/s ramp rate, followed by a soft bake at 95~\unit{\degreeCelsius} for a minute; the photoresist thickness is about 1.8~\unit{\micro\meter}. We use a Heidelberg DWL66+ laser writer with pneumatic focus mode, 25\% filter, focus offset of 10, and 70\% intensity. A two minute post-exposure bake at 110~\unit{\degreeCelsius}, and a photoresist development step with AZ300MIF for 90 seconds and followed by a $30$ second rinse in DI water are done before the etch step. 

The Ta-on-Si films are etched via a chlorine reactive ion etching (RIE) process using a PlasmaTherm Takachi SLR inductively coupled plasma (ICP) etcher. We perform two preconditioning steps before etching: first, a process at 20~mTorr, 400~W ICP, 50~W RF bias, 15~sccm and 20~sccm for Cl$_2$ and Ar, respectively, followed by a second preconditioning process similar to the device etch parameters (5.4\,mTorr, 500~W ICP, 50~W RF bias, 5~sccm each of Cl$_2$ and Ar). Photoresist is then stripped using Remover PG for an hour at 80~\unit{\degreeCelsius} on a hot plate, sonicated in consecutive beakers of acetone and 2-propanol, and dried with N$_{2}$ gas. 
 
The devices are cleaned in 30~mL of piranha solution (2:1  H$_{2}$SO$_{4}$:H$_{2}$O$_{2}$) for 20 minutes, followed by three consecutive rinses in beakers of DI water. Then we dip the device in a heated potassium hydroxide ($40\%$ KOH) solution with 10\% 2-propanol by volume at 60~\unit{\degreeCelsius} for 15 seconds, followed by three consecutive rinses in beakers of DI water and sonication in 2-propanol for three minutes. We then dip the device in the diluted (4.9\%) hydrofluoric (HF) solution for 3 minutes, followed by three consecutive rinses in beakers of DI water and sonication in 2-propanol for three minutes. We then transfer the device to the loadlock of the UHV chamber to anneal the device at 250~\unit{\degreeCelsius} for 16 hours. 

For Josephson junction fabrication, the chip then undergoes HMDS vapor treatment before spinning a bi-layer electron beam resist stack. First, MMA (MMA (8.5) MAA EL 13) is spun at 5000~rpm for 70 seconds and hard baked for 2 minutes at 175~\unit{\degreeCelsius}.  Then, PMMA (AR-P 672.045 PMMA 950K) is spun at 4000~rpm for 68 seconds and hard baked for 5 minutes at 175~\unit{\degreeCelsius}. We then spin an  anti-charging layer (Discharge x4 polymer) at 4000~rpm for 40 seconds. The resist is patterned using electron-beam lithography (Raith EBPG 5150+). Before developing, we remove the anti-charge layer with DI-water for 10 seconds.  The resist development is done in a DI Water/IPA 1:3 developer at 6~\unit{\degreeCelsius} for 150 seconds followed by 10 seconds in IPA, and dried with N$_{2}$ gas. The device is then mounted in an electron-beam evaporation system (Plassys MEB550SL3~UHV) for double-angle deposition with an undercut bilayer resist. Argon ion milling (beam voltage of 200~V, ion current of 5~mA, and accelerating voltage of 80~V for 30 seconds at a 45$^{\circ}$ angle with respect to the normal and in the direction of each junction lead) is used to remove residual hydrocarbons before aluminum deposition to reduce the surface loss due to residual resist layer. 

The Josephson junction evaporation step is performed with the following parameters. We first deposit 20~nm of Al at an angle of \ang{50}, then evaporate SiO$_{2}$ in the same configuration (1.5--3~nm), followed by a 15 minute oxidation step at 50~mbar of O$_{2}$ (99.994\%, filtered via SAES Sentrol point-of-use purifiers, Entegris GateKeeper GPUS70NX) in a separate oxidation chamber to remove pinholes in the SiO$_{2}$ layer. The second layer is deposited at a similar deposition angle with 50~nm thickness of Al. A third layer encapsulates both electrodes with SiO$_{2}$ (3~nm), followed by a 20 minute oxidation step at 10~mbar of O$_{2}$. The background pressure during Al and SiO$_{2}$ evaporation are $1\times 10^{-8}$ mbar and $5\times 10^{-8}$ mbar, respectively. After evaporation, liftoff is performed using acetone at room temperature for six hours, then sonicated in consecutive beakers of acetone and 2-propanol, and finally dried with N$_{2}$ gas. The exposure times for qubit devices are limited to a maximum of ten hours. 

After fabrication, the device is wire bonded to create electrical contacts from the chip to the PCB. Additionally, we use on-chip wire bonds to connect ground planes and avoid packaging modes. The device is enclosed in a commercial sample holder (Quantum Machines QCage.24 Chip Carrier) and mounted in a Bluefors XLD400 or LD400 dilution refrigerator within a custom-made or commercially available (QCan) mu-metal shield. A wiring diagram with the corresponding filtering and attenuation can be seen in the Supplementary Information.

Resonator measurements are conducted with vector network analyzers from Keysight (PNA-X N5241A or Streamline P5008A). Qubit time-domain measurements are conducted primarily with a Quantum Machines Operator X+ (OPX+). TLS swap spectroscopy measurements use both the OPX+ and a QICK-controlled Xilinx RFSoC ZCU216~\cite{stefanazzi_qick_2022}. The RFSoC board directly synthesizes the qubit drive and resonator readout tones in the 3--5~GHz and 6--8~GHz bands, respectively, reducing the need for external mixers. Further details are provided in the Supplementary Information.

Samples for TEM analysis are prepared as thin lamellae by focused ion beam cutting using a Helios NanoLab G3 UC dual-beam focused ion beam and scanning electron microscope (FIB/SEM) system. Sample thinning was accomplished by gently polishing the sample using a 2 kV Ga+ ion beam in order to minimize surface damage caused by the ion beam. Conventional transmission electron microscope (TEM) imaging, atomic resolution high-angle annular dark-field (HAADF) STEM imaging and energy dispersive X-ray spectroscopy (EDX) mappings were performed on a Titan Cubed Themis 300 double Cs-corrected scanning/transmission electron microscope (S/TEM), equipped with an extreme field emission gun source and a super-X EDS system. The system was operated at 300 kV.

\section{Extended Data}

\begin{table*}[h]
\centering
\caption{\label{table:T1s_T2s_Q}
\textbf{Qubit parameters, lifetimes, and coherence times for 12 qubits across four chips.} The transmon designs are similar to those reported in Refs.~\cite{Bland2025, High_fidelity2026}. The reported uncertainties for average values are standard deviations of measured values over time, and the uncertainties in maximum values are standard deviations of the fit.}
\begin{ruledtabular}
\begin{tabular}{c|c|c|c|c|c|c|c|c|c|c}
        Qubit   & Frequency &   $E_{\mathrm{C}}/h$   &   $T_{1}^\text{avg}$  &   $T_{1}^\text{max}$  &   $Q^\text{avg}$  &   $Q^\text{max}$  &   $T_{2\textrm{R}}^\text{avg}$    &   $T_{2\textrm{R}}^\text{max}$    &   $T_{2\textrm{E}}^\text{avg}$    &   $T_{2\textrm{E}}^\text{max}$    \\
            &   (GHz)   &   (MHz)   &   (ms)   &   (ms)   &   ($\times 10^{7}$)   &   ($\times 10^{7}$)   &   (ms)   &   (ms)   &   (ms)   &   (ms)   \\
       \hline
        1   &   1.31   &   90   &   2.52 $\pm$ 0.32 &   3.42 $\pm$ 0.12 &   2.1 $\pm$ 0.3 &   2.8 $\pm$ 0.1 &   0.20 $\pm$ 0.08 &   0.46 $\pm$ 0.02 &   0.82 $\pm$ 0.24 &   1.56 $\pm$ 0.06\\
        2   &   1.33   &   90   &   1.93 $\pm$ 0.21 &   2.74 $\pm$ 0.14 &   1.6 $\pm$ 0.2 &   2.3 $\pm$ 0.1 &   0.21 $\pm$ 0.08 &   0.42 $\pm$ 0.01 &   0.66 $\pm$ 0.18 &   1.15 $\pm$ 0.08\\
        3   &   1.68   &   90   &   1.46 $\pm$ 0.24 &   1.84 $\pm$ 0.05 &   1.5 $\pm$ 0.3 &   1.95 $\pm$ 0.05 &   0.37 $\pm$ 0.10 &   0.66 $\pm$ 0.02 &   0.70 $\pm$ 0.20 &   1.20 $\pm$ 0.04\\
        4   &   2.04   &   90   &   0.37 $\pm$ 0.02 &   0.40 $\pm$ 0.01 &   0.47 $\pm$ 0.02 &   0.52 $\pm$ 0.01 &   0.31 $\pm$ 0.02 &   0.35 $\pm$ 0.01 &   0.37 $\pm$ 0.03 &   0.44 $\pm$ 0.02\\
        
        5   &   3.13   &   175  &   1.03 $\pm$ 0.24 &   1.83 $\pm$ 0.07 &   2.0 $\pm$ 0.5 &   3.6 $\pm$ 0.1 &   0.25 $\pm$ 0.09 &   0.53 $\pm$ 0.02 &   0.64 $\pm$ 0.15 &   1.16 $\pm$ 0.09\\
        6   &   3.21   &   175  &   0.92 $\pm$ 0.18 &   1.41 $\pm$ 0.03 &   1.9 $\pm$ 0.4 &   2.85 $\pm$ 0.07 &   0.28 $\pm$ 0.08 &   0.48 $\pm$ 0.02 &   0.46 $\pm$ 0.14 &   0.77 $\pm$ 0.04\\
        7   &   3.23   &   175  &   0.94 $\pm$ 0.22 &   1.59 $\pm$ 0.06 &   1.9 $\pm$ 0.5 &   3.2 $\pm$ 0.1 &   0.15 $\pm$ 0.03 &   0.27 $\pm$ 0.03 &   0.25 $\pm$ 0.04 &   0.42 $\pm$ 0.02\\
        8   &   3.09   &   175  &   0.58 $\pm$ 0.11 &   0.99 $\pm$ 0.04 &   1.1 $\pm$ 0.2 &   1.9 $\pm$ 0.1 &   0.28 $\pm$ 0.07 &   0.46 $\pm$ 0.03 &   0.58 $\pm$ 0.09 &   0.84 $\pm$ 0.05\\
        9   &   3.86   &   175  &   0.78 $\pm$ 0.23 &   1.59 $\pm$ 0.06 &   1.9 $\pm$ 0.6 &   3.9 $\pm$ 0.2 &   0.17 $\pm$ 0.06 &   0.43 $\pm$ 0.03 &   0.09 $\pm$ 0.03 &   0.28 $\pm$ 0.02\\
        
        10  &   3.53   &   175  &   0.83 $\pm$ 0.16 &   1.33 $\pm$ 0.03 &   1.8 $\pm$ 0.4 &   2.9 $\pm$ 0.1 &   0.28 $\pm$ 0.08 &   0.52 $\pm$ 0.09 &   0.80 $\pm$ 0.13 &   1.20 $\pm$ 0.05\\
        11  &   3.58   &   175  &   0.53 $\pm$ 0.09 &   0.75 $\pm$ 0.01 &   1.2 $\pm$ 0.2 &   1.69 $\pm$ 0.03 &   0.13 $\pm$ 0.03 &   0.27 $\pm$ 0.05 &   0.52 $\pm$ 0.13 &   0.87 $\pm$ 0.03\\
        12  &   4.54   &   175  &   0.50 $\pm$ 0.10 &   0.72 $\pm$ 0.01 &   1.4 $\pm$ 0.3 &   2.04 $\pm$ 0.04 &   0.15 $\pm$ 0.04 &   0.24 $\pm$ 0.01 &   0.44 $\pm$ 0.16 &   0.75 $\pm$ 0.04\\

   \end{tabular}
   \end{ruledtabular}
\end{table*}

\section{Supplementary Information}

\section{Estimating the Microwave Loss in Deposited \texorpdfstring{SiO$_2$}{SiO₂}}
We use Ta-on-Si resonators to estimate the loss contribution of evaporated SiO$_{2}$. We fabricate Ta-on-Si co-planar waveguide (CPW) and lumped-element (LE) resonators similar to what is reported in Ref.~\cite{Bland2025}. The post-fabrication process includes cleaning in 30~mL of piranha solution (2:1  H$_{2}$SO$_{4}$:H$_{2}$O$_{2}$) for 20 minutes, followed by three consecutive rinses in beakers of DI water, and then dipping the device in a buffered oxide etch (10:1 BOE) for 20 minutes, followed by three consecutive rinses in beakers of DI water, then sonication in 2-propanol for three minutes. We grow the SiO$_{2}$ by electron beam evaporation in a UHV chamber (Plassys) or by plasma-enhanced chemical vapor deposition (PECVD) in a HV chamber on the metal-air and substrate-air interfaces of the Ta-on-Si resonators. The surface participation of the substrate-air interface is an order of magnitude higher compared to the metal-air interface, which makes the measured resonators sensitive to the microwave loss of evaporated SiO$_{2}$. The background pressures during deposition for the UHV and HV chambers are $5\times 10^{-8}$ mbar and $1\times 10^{-7}$ mbar, respectively.  

\begin{figure}[!htbp]
   \centering
  \includegraphics[width=0.75\textwidth,trim={5.080bp 8.080bp 2.080bp 5.080bp},clip]{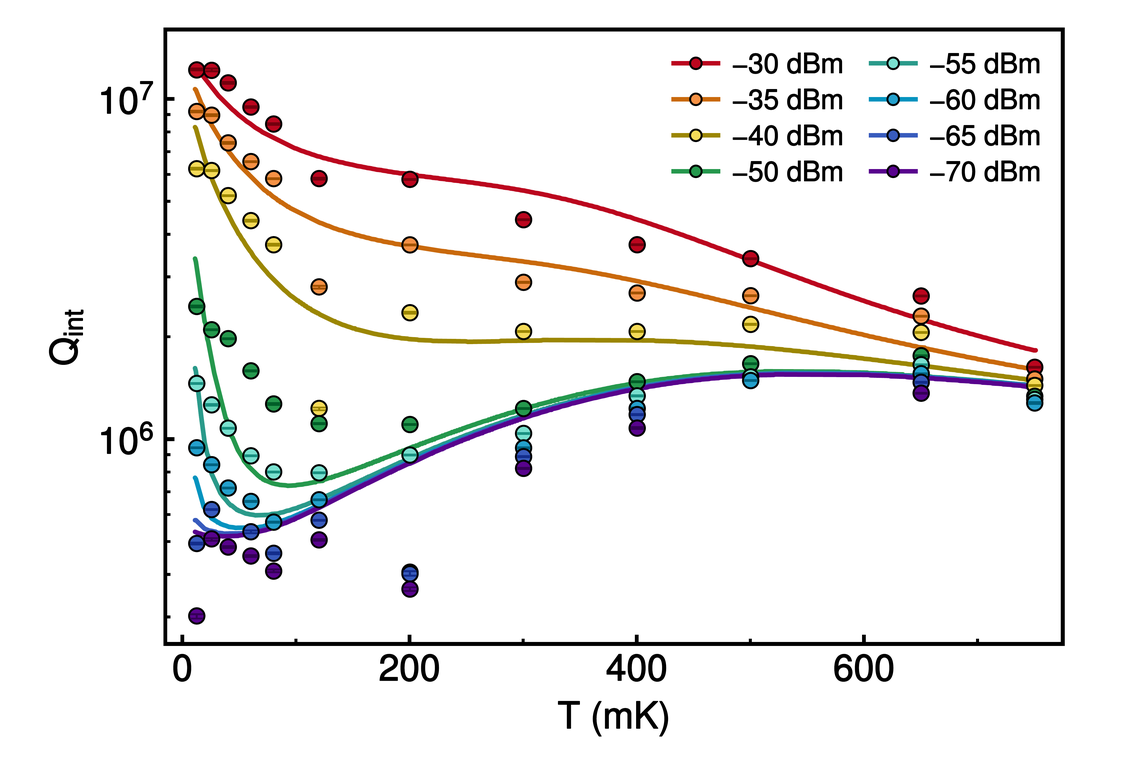}
  \caption{\textbf{Power and Temperature Measurements of Ta-on-Si Resonator with Evaporated SiO$_{2}$}: $Q_\text{int}$ as a function of temperature for a characteristic Ta-on-Si resonator with 14~nm of evaporated SiO$_{2}$ in a UHV chamber, with varying applied microwave power from $-30$~dBm (red) to $-70$~dBm (purple). Solid lines show the best fit to the dataset following the model in~\cite{crowley2023disentagling}. The data presented are for a quarter-wave guide resonator with a centerpin width of $\sim$29 $\mu m$ and a gap size of 12$\mu m$. Error bars for each data point represent the standard deviation of the fit.
  }
   \label{FigS1}
\end{figure}

We evaporate 14~nm of SiO$_{2}$ on the metal-air and substrate-air interfaces of 14 CPW and LE resonators. We then measure $Q_\text{int}$ as a function of temperature and microwave power to estimate $Q_{\text{TLS,0}}$ (Extended Data Fig.~\ref{FigS1}). We model the measured $Q_\text{int}$ with three loss terms: TLSs contribution ($Q_{\text{TLS}}$), equilibrium quasi-particles ($Q_{\text{QP}}$), and a separate power and temperature-independent loss ($Q_{\text{other}}$)~\cite{crowley2023disentagling, Bland2025}. 

\begin{equation}\label{eq:Qint}
    \frac{1}{Q_{\text{int}}} = \frac{1}{Q_{\text{TLS}}(\bar{n}, T)} + \frac{1}{Q_{\text{QP}}(T)} + \frac{1}{Q_{\text{other}}}
\end{equation}

At millikelvin temperatures and single-photon powers, the dominant source of loss is TLSs. Therefore, we extract the inverse linear absorption from TLSs, $Q_{\text{TLS,0}}$.

\begin{equation}
    Q_{\text{TLS}}(\bar{n}, T) = Q_{\text{TLS,0}} \frac{\sqrt{1+(\frac{\bar{n}^{\beta_{2}}}{DT^{\beta_{1}}})\tanh(\frac{\hbar\omega}{2k_{B}T})}}{\tanh(\frac{\hbar\omega}{2k_{B}T})}
\end{equation}
where $\omega$, $T$, $\bar{n}$, and $Q_{\text{TLS,0}}$ are the center angular frequency of the resonator, temperature, the intra-cavity photon number, and the inverse linear absorption from TLSs, respectively. $D$, $\beta_{1}$, and $\beta_{2}$ are fit parameters characterizing TLS saturation. We summarize the extracted $Q_{\text{TLS,0}}$ for Ta-on-Si resonators with evaporated SiO$_{2}$ in Table~\ref{table:QTLS}.

\FloatBarrier
\begin{table}[!htbp]
\centering
\caption{\label{table:QTLS} Summary of $p_{\textrm{MS}}$, resonator type, chamber vacuum conditions, and $Q_{\textrm{TLS,0}}$ for the resonators presented in Fig.~1a of the main text. Error for each data point represent the standard deviation of the fit to the loss model Eq.~\ref{eq:Qint}.}
\begin{tabular}{cccc}
    \hline
    \hline
    $p_{\textrm{MS}}$ $(\times 10^{-4})$ &   Resonator   &  Chamber & $Q_{\textrm{TLS,0}}$ $(\times 10^{6})$\\
    \hline
    1.39    &   LE  &   UHV &   (1.83 $\pm$ 0.43)\\
    1.00    &   LE  &   UHV &   (2.17 $\pm$ 0.36)\\
    4.32    &   LE  &   UHV &   (0.89 $\pm$ 0.14)\\
    2.24    &   LE  &   UHV &   (1.56 $\pm$ 0.16)\\

    5.19    &   CPW  &   UHV &   (0.49 $\pm$ 0.06)\\
    4.47    &   CPW  &   UHV &   (0.66 $\pm$ 0.04)\\
    3.52    &   CPW  &   UHV &   (0.62 $\pm$ 0.03)\\
    18.8    &   CPW  &   UHV &   (0.19 $\pm$ 0.02)\\
    10.9    &   CPW  &   UHV &   (0.22 $\pm$ 0.05)\\
    6.23    &   CPW  &   UHV &   (0.42 $\pm$ 0.03)\\
    \hline
    4.88    &   CPW  &   HV &   (0.15 $\pm$ 0.01)\\
    4.38    &   CPW  &   HV &   (0.18 $\pm$ 0.01)\\
    3.71    &   CPW  &   HV &   (0.21 $\pm$ 0.01)\\
    5.84    &   CPW  &   HV &   (0.11 $\pm$ 0.01)\\

    \hline
    \hline
\end{tabular}
\end{table}

We plot the extracted $Q_{TLS,0}$ as a function of surface participation ratio ($p_{MS}$) to estimate the surface loss contribution (Fig.~1a of the main text). We estimate the total surface loss for measured Ta-on-Si resonators with 14~nm of SiO$_{2}$ evaporated in UHV (e-beam) or HV (PECVD) chambers as Total Measured Loss (UHV) $= (4.1 \pm 0.2)\times 10^{-3}$ and Total Measured Loss (HV) $= (1.4 \pm 0.1)\times 10^{-2}$, respectively. We then isolate the loss tangent of evaporated SiO$_{2}$ using Eq.~\ref{eq:loss},

\begin{equation}
    \text{Total Measured Loss} = \underbrace{p_\text{MA} \tan \delta_\text{MA} + p_\text{SA} \tan \delta_\text{SA} + p_\text{MS} \tan \delta_\text{MS}}_{\text{Surface Loss Measured for Ta-on-Si Resonators}} + p_\text{SiO$_2$, MA} \tan \delta_\text{SiO$_2$} + p_\text{SiO$_2$, SA} \tan \delta_\text{SiO$_2$}
    \label{eq:loss}
\end{equation}
where the surface loss measured for Ta-on-Si resonators is $(11.3 \pm 0.5) \times 10^{-4}$~\cite{Bland2025}. The loss tangents for evaporated SiO$_{2}$ in UHV and HV are found to be $(1.1 \pm 0.1) \times 10^{-4}$ and $(4.9 \pm 0.4) \times 10^{-4}$ per 2.5~nm, respectively. Here we compare to 2.5~nm because it is similar to the oxide thickness for bare Ta-on-Si devices.

We simulate the surface participation ratios at metal-air ($p_\text{SiO$_2$, MA}$) and substrate-air ($p_\text{SiO$_2$, SA}$) interfaces following the procedure described in \cite{crowley2023disentagling, Bland2025}, where the electric field energy in 14~nm interfacial layers with $\epsilon=10$ is computed using a 2D cross section in Ansys Maxwell. The electric field energy is also computed in the Si substrate with $\epsilon_{\text{Si}}=11.7$. The surface participation ratios are adjusted to account for the effect of trench profile in Si substrate~\cite{Bland2025}.

\section{Comparison of Hydrocarbon Contamination from Different Deposition Techniques}

\begin{figure}[!htbp]
   \centering
  \includegraphics[width=0.45\textwidth,trim={6.520bp 6.520bp 5.440bp 3.160bp},clip]{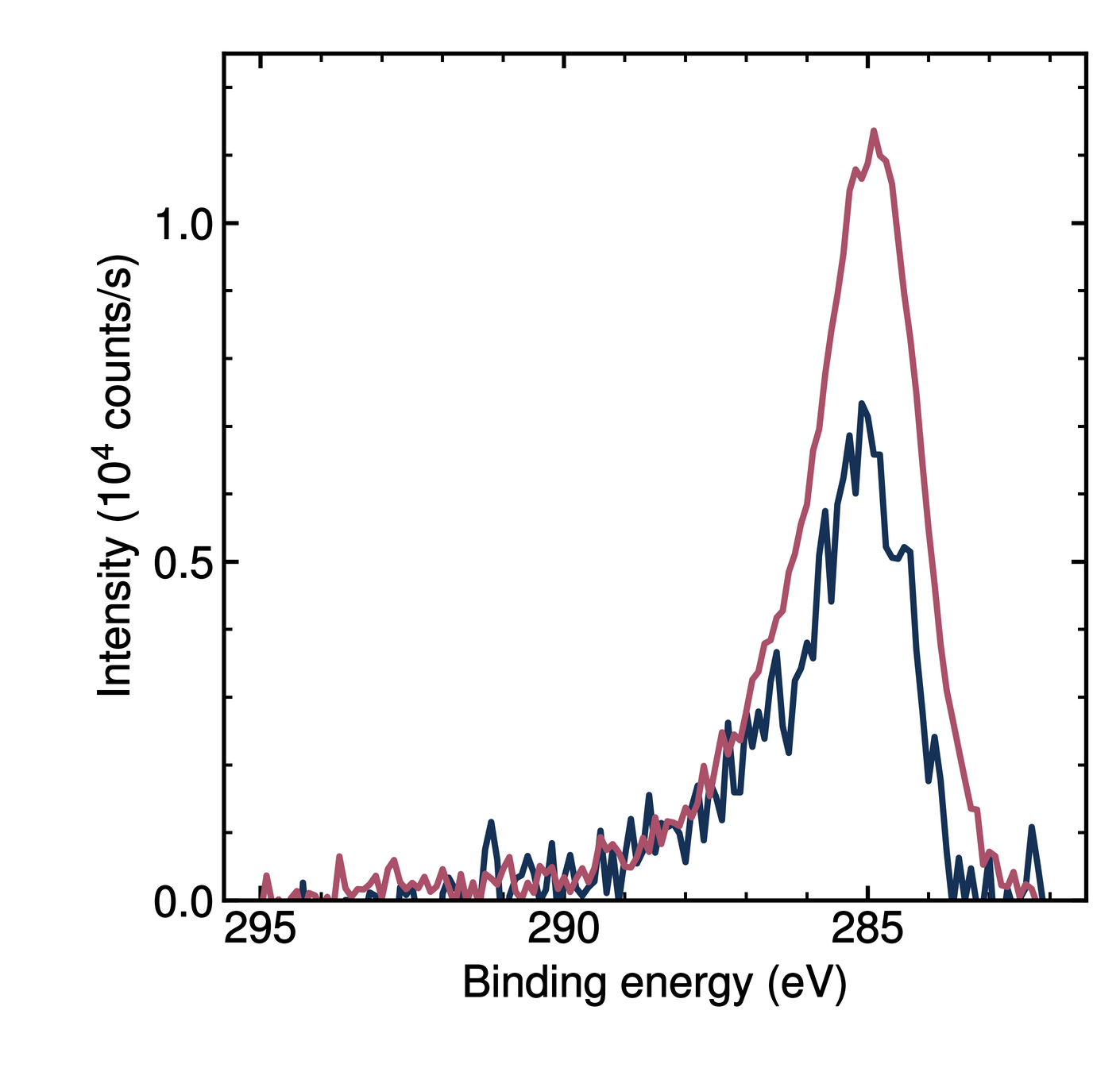}
  \caption{\textbf{C1s XPS Spectra of Evaporated SiO$_{2}$}: 
  C1s XPS on SiO$_{2}$ evaporated by electron beam evaporation in a UHV chamber (blue) and plasma-enhanced chemical vapor deposition (PECVD) in a HV chamber (red). The C1s XPS spectra for UHV and PECVD in a HV chamber show a 1.6 times higher intensity for the C$-$O chemical state peak at $\sim$286~eV, indicating higher hydrocarbon contamination in SiO$_{2}$ grown by PECVD method in an HV chamber. 
  }
   \label{FigS2}
\end{figure}

We perform XPS measurements on SiO$_{2}$ evaporated via electron beam evaporation in a UHV chamber (Plassys) and plasma-enhanced chemical vapor deposition (PECVD) in an HV chamber. These films were grown on a clean substrate with no resist to eliminate other sources of contamination. The C1s spectra show higher intensity carbon peaks for the SiO$_{2}$ evaporated via PECVD in a HV chamber, suggesting the presence of about 1.6 times as much hydrocarbon contamination (Extended Data Fig.~\ref{FigS2}). The higher hydrocarbon contamination in SiO$_{2}$ grown by PECVD is correlated with the higher microwave loss in the resonator measurements, pointing to a potential microscopic source of TLSs.


\section{Characterization of the Al-\texorpdfstring{SiO$_2$}{SiO₂} Interface}

\begin{figure}[h]
   \centering
  \includegraphics[width=0.9\textwidth]{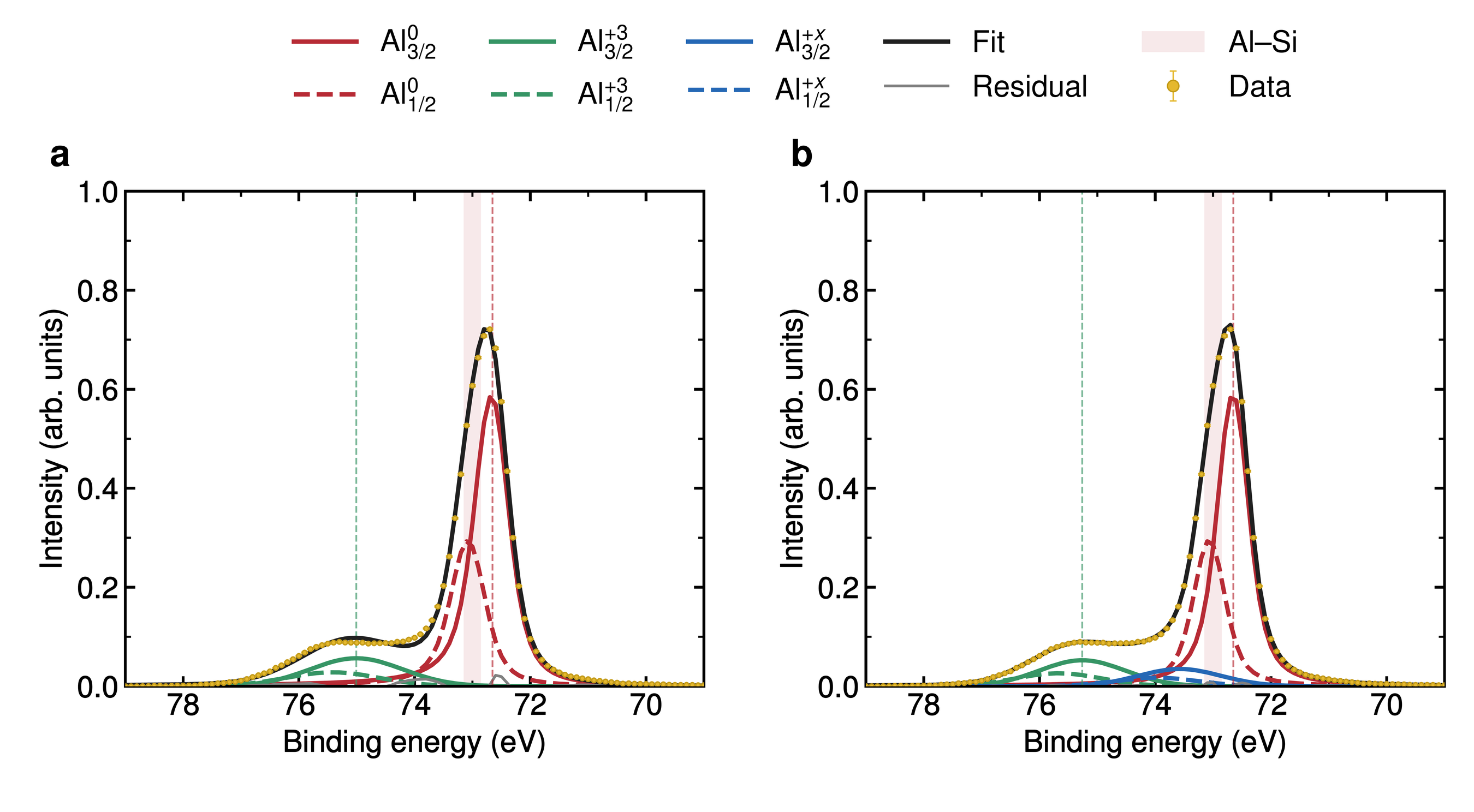}
  \caption{\textbf{Al2p XPS Spectrum at Al-SiO$_{2}$ Interface}: The Al2p spectrum shows a reduced oxide peak at the interface. (a) Modeling the Al2p spectrum with two Lorentzian (red) and two Gaussian lineshapes (green) for the metallic and oxide peaks fails to completely describe the data. The estimated reduced chi-squared statistic is 24.3. (b) Introducing additional Gaussian lineshapes (blue) around $\sim73-75$~eV improves the fit quality with a reduced chi-squared statistic of 2.4. The estimated total surface oxide thickness from our analysis is $1.1 \pm 0.1$~nm. The red shade refers to the Al-Si binding energy region~\cite{REBOUTA2015203}.
    }
   \label{FigS3}
\end{figure}

We perform XPS measurements on 20~nm of Al coated with 3~nm of SiO$_{2}$ evaporated in a UHV chamber (Plassys). The Al2p spectrum shows peaks split by spin-orbit coupling associated with metallic Al at $\sim$72.6~eV. We see a weaker signal at $\sim$75~eV associated with aluminum oxide. We model the Al2p peaks with two Lorentzian and Gaussian lineshapes for the metallic and oxide peaks, respectively (Extended Data Fig.~\ref{FigS3}a)~\cite{Hedrick2026}. The model fails to completely capture the data around the oxide peak $\sim73-75$~eV; the fit has a reduced chi-squared statistic of 24.3. We include an additional Al oxide species at intermediate binding energies, $\sim$73.6~eV, to improve the fitting and consequently obtain a reduced chi-squared statistic of 2.4 (Extended Data Fig.~\ref{FigS3}b). The estimated total surface oxide thickness, including both species, from our analysis is $1.1 \pm 0.1$~nm. The exact nature of the intermediate binding energy peak is unknown, but may arise from the interface between Al and SiO$_{2}$.

\begin{figure}[h]
   \centering
  \includegraphics[width=0.4\textwidth,trim={6.447bp 6.520bp 0.000bp 3.160bp},clip]{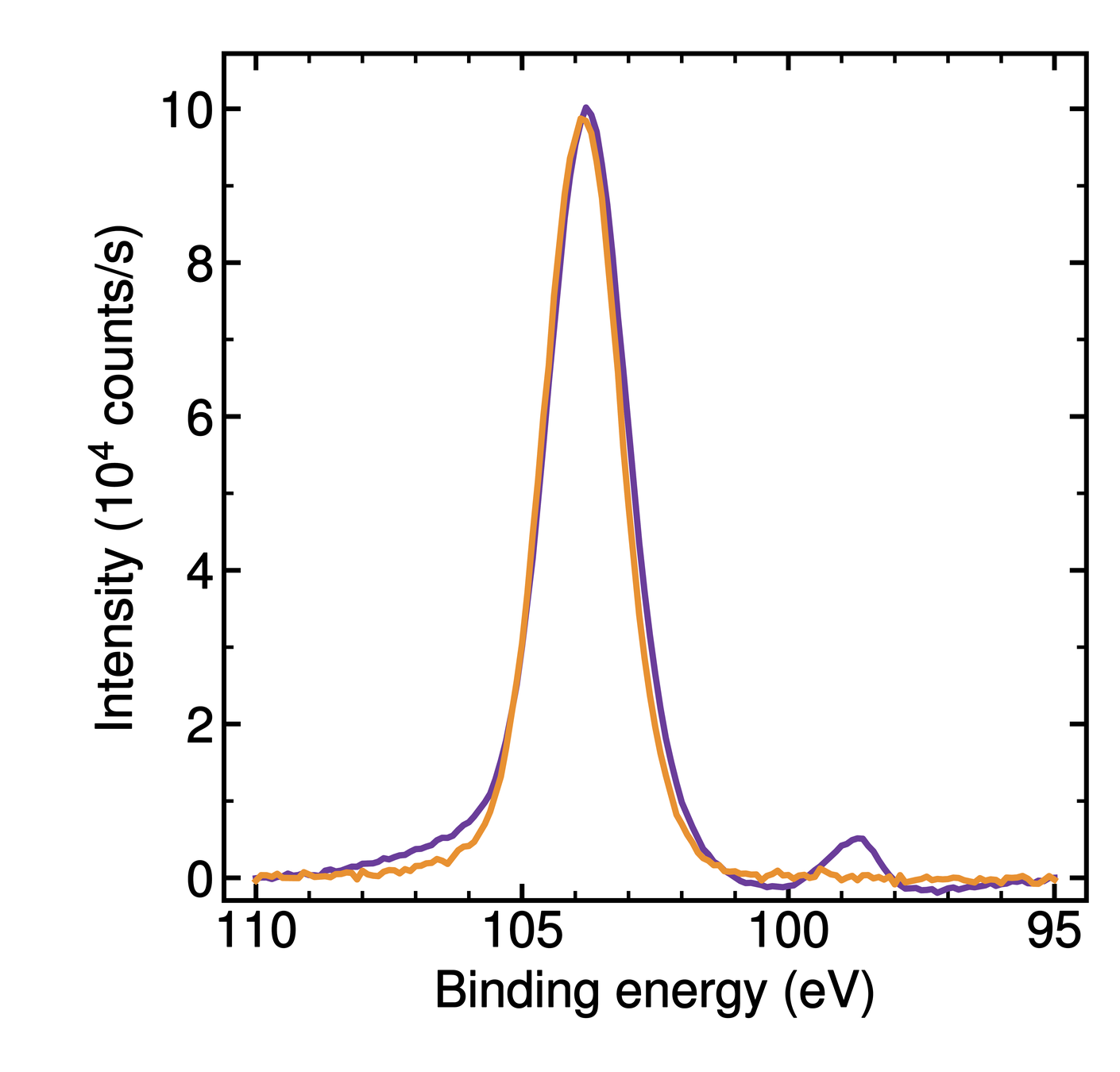}
  \caption{\textbf{Si2p XPS Spectra for SiO$_{2}$ on Al Metal and Tantalum Oxide}: The Si2p spectra show a peak at $\sim$104~eV for the Si$^{+4}$ oxidation state for both SiO$_{2}$ on Al (purple) and tantalum oxide (orange). The SiO$_{2}$ on Al spectrum shows a weak metallic signal which is absent for the SiO$_{2}$ on tantalum oxide spectrum.
    }
   \label{FigS4}
\end{figure}

We also compare the Si2p spectra of SiO$_{2}$ evaporated on Al metal and Ta oxide (Extended Data Fig.~\ref{FigS4}). In both spectra we see a Gaussian lineshape at $\sim$104~eV corresponding to the Si$^{+4}$ oxidation state. We additionally see a weak Lorentzian lineshape for Si$^{0}$ in the SiO$_{2}$ deposited on Al spectrum that is absent in the SiO$_{2}$ on Ta oxide spectrum. The appearance of a weak metallic peak for SiO$_{2}$ on Al may be related to the presence of the interface oxide peak visible in the Al2p spectra. We note that it is absent for the case of SiO$_{2}$ on tantalum oxide, indicating that it likely arises from the interface with a metal.

XPS data are taken using a Nexsa G2 X-ray Photoelectron Spectrometer System, using monochromated Al K$\alpha$ (1486 eV) X-ray sources. XPS spectra of the Al2p core transition were averaged over 10 scans with a spot size of 400~\si{\micro\meter} and a dwell time of 50 ms.

\section{Tunnel Barrier Characteristics of \texorpdfstring{SiO$_2$}{SiO₂} Tunnel Junctions}

\begin{figure}[!htbp]
   \centering
  \includegraphics[width=1\textwidth]{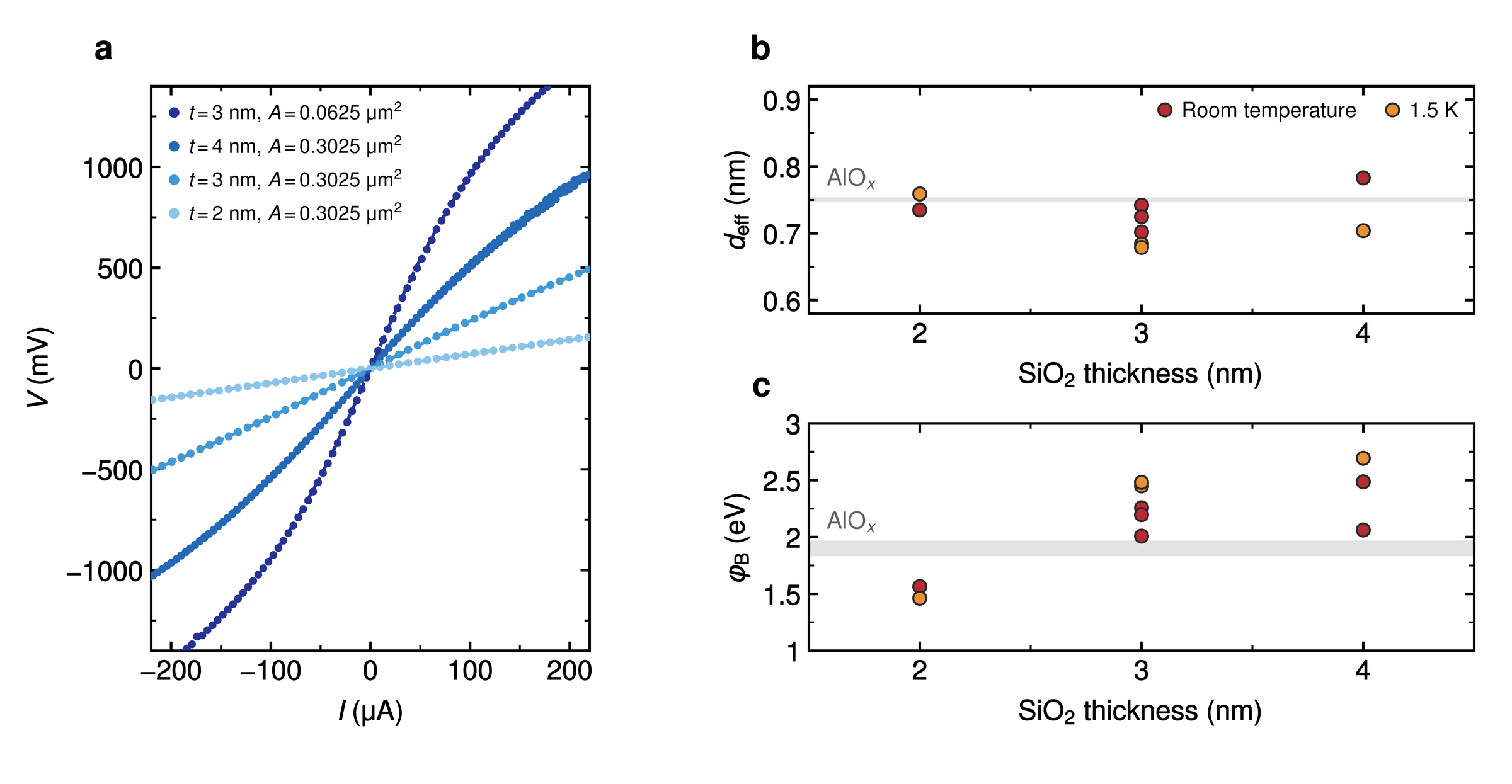}
  \caption{\textbf{I-V Characterization of SiO$_2$ Tunnel Junctions}:
  (a) High-voltage bias I-V plots of SiO$_2$ tunnel junctions at 1.5 K. Fits to the data using a Simmons-type tunneling model are shown by the dashed lines.
  (b) Extracted tunnel barrier thickness and (c) barrier height vs. deposited SiO$_2$ thickness. Data points in red and orange were taken at room temperature and at 1.5 K, respectively. The light gray bands represent corresponding values obtained from the I-V characteristics of the three control Al$_{2}$O$_{3}$ tunnel junctions. Error bars are omitted because they are small: the statistical uncertainties of the fitted parameters are at most 0.01 nm for $d_{\text{eff}}$ and 0.07 eV for $\phi_B$. The spread between devices of the same SiO$_2$ thickness reflects device-to-device variation, which is much larger than these fit uncertainties.}
   \label{FigS5}
\end{figure}

We perform current-voltage (I-V) measurements of SiO$_2$ tunnel junctions at high-voltage bias above the transition temperature ($T_c$) of Al to extract the tunnel barrier thickness and height. We measure a total of six SiO$_2$ junctions of varying overlap area $A$ and deposited SiO$_2$ thickness $t$, as well as three Al$_{2}$O$_{3}$ junctions, which act as our control. Extended Data Fig.~\ref{FigS5}a shows measured I-V curves of four of our SiO$_2$ junctions taken at $T$ = 1.5 K. We fit this data using a Simmons-type tunneling model~\cite{simmons_1963, tsu-esaki_tunneling_1973}, where the current is given by
\begin{equation}
\label{eq:simmons_IV}
    I(V) = A\frac{e\,m_e}{2 \pi^2\hbar^3}\int_{-\infty}^{\infty}N(E,V)\ \mathcal{T}(E,V)\ dE,
\end{equation}
where $A$ is the overlap area of the junction, $e$ is the electron charge, $m_e$ is the free electron mass, and $V$ is the applied voltage bias. $N(E,V)$ is the Tsu-Esaki supply function~\cite{tsu-esaki_tunneling_1973} given by
\begin{equation}
    N(E,V) = k_BT\, \ln \left(\frac{1+e^{-E/k_BT}}{1+e^{-(E+eV)/k_BT}}\right).
\end{equation}
$\mathcal{T}$ is the probability that an electron of energy $E$ tunnels through the barrier in the Wentzel–Kramers–Brillouin–Jeffreys (WKBJ) approximation~\cite{stratton_volt-current_1962, simmons_1963}:
\begin{equation}
    \mathcal{T}(E,V) = \exp\left( -\frac{2}{\hbar} \int_0^d \!\sqrt{2m^*(U(x)-E)}\ dx \right),
\end{equation}
where $m^*$ is the electron effective mass in the barrier region, $d$ is the thickness of the potential barrier, $E$ is the electron energy normal to the barrier measured from the Fermi level at $x=0$, and $U(x)$ is the form of the potential barrier. We assume a trapezoidal potential barrier of the form 
\begin{equation}
    U(x) = \phi_1 + (\phi_2 - \phi_1 - eV)\frac{x}{d},\ \ 0\leq x \leq d, 
\end{equation}
where $\phi_1$ and $\phi_2$ are the potential barrier heights at the oxide-electrode interfaces.

High-voltage bias I-V data are fit by numerically integrating Eq. \ref{eq:simmons_IV}. We note that this model does not yield the absolute barrier thickness $d$, but the barrier thickness scaled by the electron effective mass in the barrier: $d_{\text{eff}} = d\sqrt{m^*/m_e}$. We report $d_{\text{eff}}$ and the average barrier height, $\phi_B = \frac{1}{2}(\phi_1+\phi_2)$, of our SiO$_2$ junctions as well as of the three control Al$_{2}$O$_{3}$ junctions in Extended Data Fig.~\ref{FigS5}b,c. Note that we set $A$ to be the nominally designed area of our tunnel junctions. Since tunneling in a typical tunnel junction is dominated by a small percentage of the area~\cite{zeng_junction_thickness_variation_2015, kennedy_junction_thickness_variation_2025}, the absolute values of $\phi_B$ and $d_{\text{eff}}$ extracted from our fits are likely overestimated. As noted in the main text, we see an increase in the potential barrier height, $\phi_B$, with the thickness of the deposited SiO$_2$, without a corresponding increase in effective barrier thickness.

\begin{figure}[!htbp]
   \centering
  \includegraphics[width=5.0in]{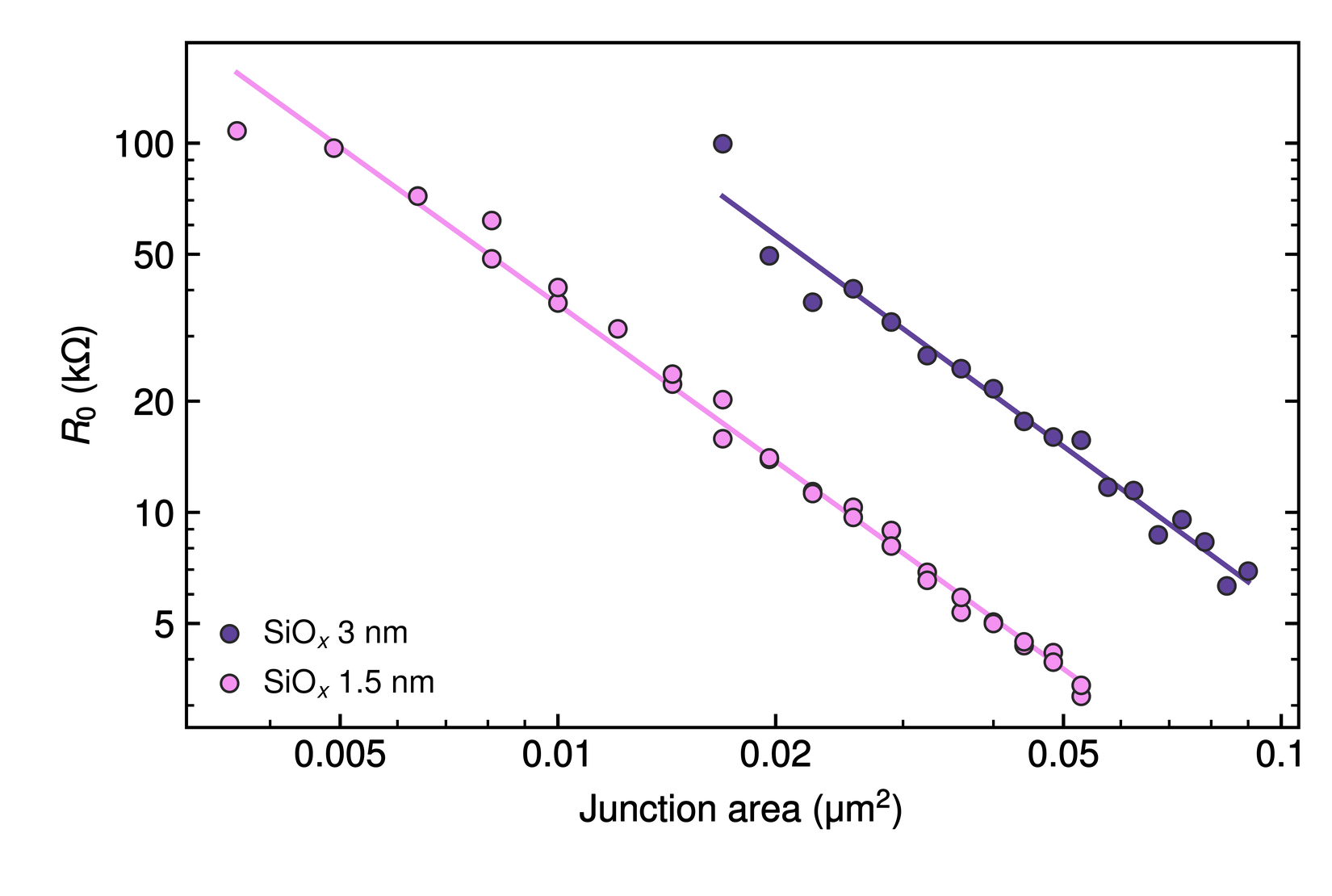} 
  \caption{\textbf{Junction resistance versus area.} Junction normal-state resistance $R_0$ versus area $A$ for SiO$_2$ junctions with tunnel barrier thicknesses of 1.5~\unit{\nano\meter} (pink) and 3~\unit{\nano\meter} (purple). The data (solid circles) are fitted to an inverse power law $R_0 \propto 1/A^{\alpha}$ (solid lines), giving $\alpha=1.41\pm0.02$ and $1.44\pm0.06$, respectively.}
   \label{FigS6}
\end{figure}

We also fabricated arrays of SiO$_2$ junctions where the nominal junction overlap area ($A$) is varied for two different thicknesses ($t$) of the SiO$_2$ tunnel barrier: $t=$ 1.5~\unit{\nano\meter} and $t=$ 3~\unit{\nano\meter}. We measure the normal-state resistance $R_0(A;t)$ of these junctions with the two-probe method at room temperature, shown in Extended Data Fig.~\ref{FigS6}. We find that $R_0(A;t)$ follows an inverse power law scaling with junction overlap area for both junction thicknesses.

\section{TLS Spectroscopy with Flux-Tunable Transmons}

\FloatBarrier \subsection{Experimental and fitting procedures}

We perform swap spectroscopy~\cite{barends2013coherent,
Klimov2018fluctuations, colao_zanuz2025mitigating} on five flux-tunable transmons, two with Al$_2$O$_3$ and three with SiO$_2$ Josephson junctions. Each qubit contains two junctions in a SQUID loop, allowing its frequency to be tuned dynamically by an applied magnetic flux pulse. We target a nominally symmetric SQUID, where the two junctions have the same overlap area and critical current. 

\begin{figure}[p]
    \centering
    \includegraphics[width=\textwidth]{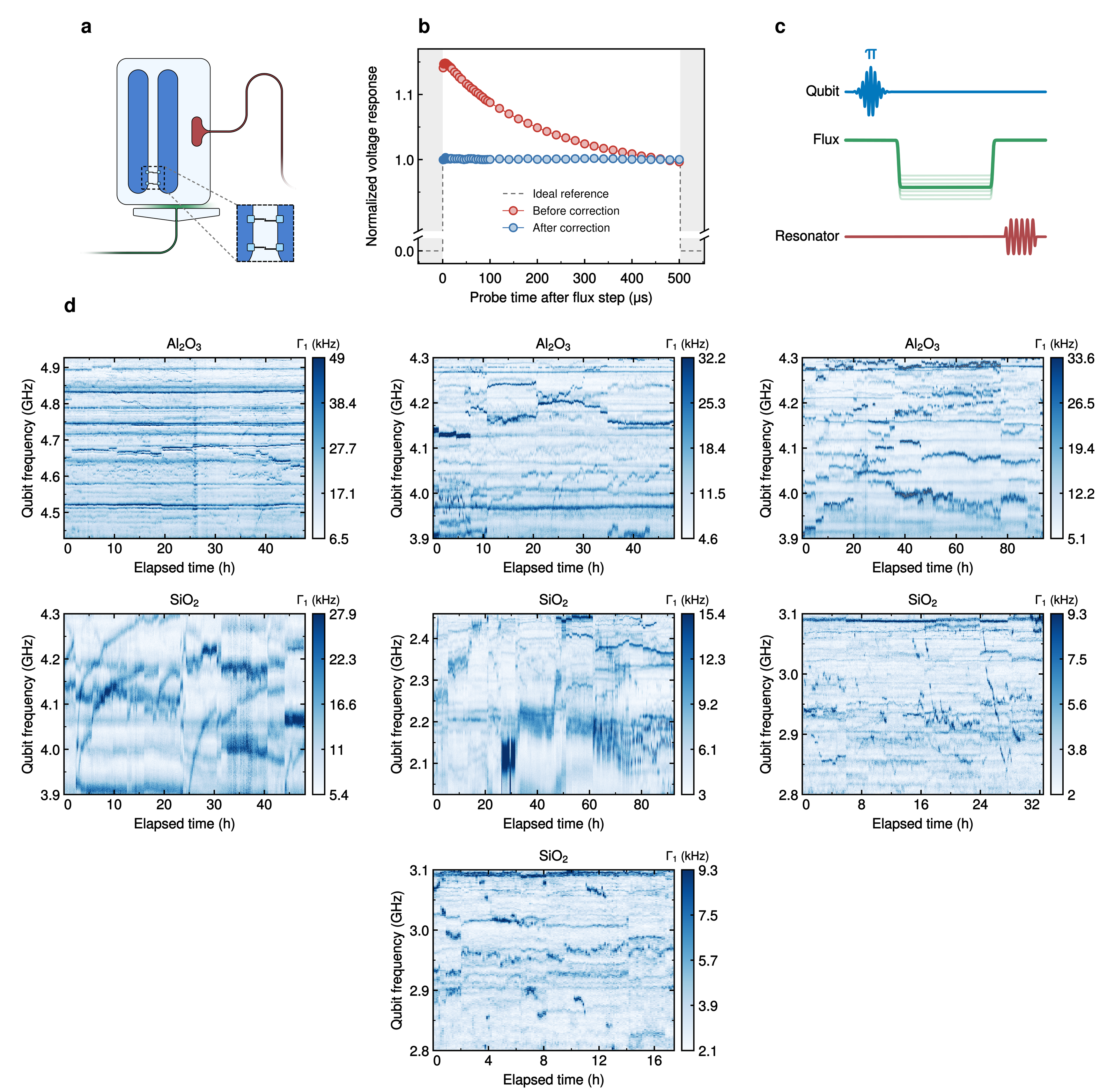}
    \caption{\textbf{Flux-tunable transmon design and TLS spectroscopy.}
    (a) Device schematic showing the transmon capacitor (blue), readout resonator (red) and flux-bias line (green). The inset shows the two Josephson junctions forming the SQUID loop.
    (b) Representative normalized voltage response to a flux step before (red) and after (blue) predistortion correction. The dashed line indicates the ideal response.
    (c) Swap spectroscopy pulse sequence. A $\pi$ pulse excites the qubit at its parking frequency, followed by a flux pulse that brings it to the interaction frequency for a variable duration before returning to the parking frequency for readout. Faint green traces indicate different voltage step magnitudes to achieve different interaction frequencies.
    (d) Measured relaxation rate, $\Gamma_1=1/T_1$, versus frequency and elapsed time for all seven datasets, ordered as in Table~\ref{tab:tls-acquisition}: datasets 1--3 in the top row (Al$_2$O$_3$), 4--6 in the middle row, and 7 centered in the bottom row (SiO$_2$). Each map spans its measurement duration and scanned frequency band. Elapsed time is measured from the start of each dataset. Datasets 2 and 3 are separate measurements of qubit 2, while datasets 6 and 7 are separate measurement series from qubit 5.
    }
    \label{FigS7}
\end{figure}

To thread flux into the SQUID loop locally, we introduce a T-shaped flux-bias line (FBL) next to the qubit (Extended Data Fig.~\ref{FigS7}a). The SQUID is placed at the edge of the double capacitor-pad structure to facilitate flux coupling with the FBL. This junction placement contrasts with the fixed-frequency qubit design used in this work, which follows Ref.~\cite{Bland2025}, where a single junction is placed at the center of the capacitor pads. The capacitor pads are separated by a nominal 70~\unit{\micro\meter} gap. The qubit parameters are summarized in Table~\ref{tab:tunable-qubit-params}.

The flux-bias line also introduces an additional relaxation channel. Black-box quantization simulations~\cite{Nigg2012} of the design in AWR Microwave Office suggest substantial Purcell loss through capacitive coupling to the FBL. This contribution to the qubits' total relaxation is estimated to be approximately $\Gamma_{1,\mathrm{Purcell}}\lesssim 1.0$~\unit{\kilo\hertz} to $2.0$~\unit{\kilo\hertz}.

\begin{table}[!htbp]
    \centering
    \caption{
    Parameters of the five flux-tunable transmons.
    Here, $f_q^{\max}$ is the maximum qubit frequency,
    $E_C$ is the charging energy, and $M$ is the mutual
    inductance between the flux-bias line and the SQUID.
    }
    \label{tab:tunable-qubit-params}
    \small
    \renewcommand{\arraystretch}{1.25}
    \setlength{\tabcolsep}{12pt}
    \begin{tabular}{clccc}
        \hline
        Qubit
        & Junction type
        & $f_q^{\max}$ (GHz)
        & $E_C/h$ (GHz)
        & $M$ (pH) \\
        \hline
        1 & Al$_2$O$_3$ & 5.028 & 0.18 & 1.27 \\
        2 & Al$_2$O$_3$ & 4.368 & 0.18 & 0.59 \\
        3 & SiO$_2$     & 5.037 & 0.18 & 0.60 \\
        4 & SiO$_2$     & 2.566 & 0.18 & 0.57 \\
        5 & SiO$_2$     & 3.156 & 0.15 & 0.52 \\
        \hline
    \end{tabular}
\end{table}

We repeatedly sweep each qubit across a 300--500~MHz-wide frequency band, measuring the relaxation rate, $\Gamma_1=1/T_1$, as a function of frequency and time. The qubits cover frequency bands between approximately 2 and 5~GHz, with acquisition times ranging from 17 to 94~hours across seven datasets (Table~\ref{tab:tls-acquisition}). When the qubit is resonant with a TLS, its relaxation rate increases. Resolving these resonances requires the qubit frequency to remain constant during the interaction interval. However, we observe a frequency drift following the flux step, consistent with distortions introduced by the flux-bias line~\cite{Rol2020,Hellings2025}. This causes the qubit to sample different parts of the TLS spectrum during a single interaction interval. We therefore calibrate and predistort the flux pulses before acquiring the relaxation spectra. 

We characterize the qubit's response to a flux step by measuring its frequency at different delays following the step. Starting from the parking bias at the qubit's upper flux sweet spot, we apply a step to the intended interaction bias and probe the qubit with a spectroscopy pulse after a delay $t_{\mathrm{d}}$. Sweeping the probe frequency at each delay gives the qubit frequency response as a function of time after the step. 

We model the measured frequency transient as an exponential relaxation, together with a term describing an initial rise followed by a decay,
\begin{equation}
    f_{\mathrm{q}}(t_{\mathrm{d}})
    =
    f_{\infty}
    + A e^{-t_{\mathrm{d}}/\tau_{\mathrm{p}}}
    + B\left(1-e^{-t_{\mathrm{d}}/\tau_{\mathrm{r}}}\right)
    e^{-t_{\mathrm{d}}/\tau_{\mathrm{b}}},
    \label{eq:flux_frequency_transient}
\end{equation}
where $f_{\infty}$ is the long-time qubit frequency, $A$ and $B$ are transient amplitudes, and $\tau_{\mathrm{p}}$, $\tau_{\mathrm{r}}$ and $\tau_{\mathrm{b}}$ are the corresponding relaxation, rise, and decay times. We fit the measured qubit frequency to this model and convert the fitted response to a flux-bias voltage using a separately measured frequency--bias calibration. Numerically inverting this voltage response gives the piecewise-constant waveform used for predistortion. Extended Data Fig.~\ref{FigS7}b shows the normalized voltage step response with and without the predistortion correction.

For the relaxation measurement, we first initialize the qubit in its ground state using measurement-based active reset~\cite{Riste2012,yang_real-time_2026} and apply a $\pi$-pulse at its parking frequency at the flux sweet-spot. We then apply a predistorted flux pulse to bring the qubit to the desired interaction frequency, where it remains for a variable delay $\tau$. Following the interaction hold, the qubit returns to its parking frequency for readout. The pulse sequence is shown in Extended Data Fig.~\ref{FigS7}c. We estimate $\Gamma_1$ from measurements at the interaction delays summarized in Table~\ref{tab:tls-acquisition}. Sampling a smaller number of delays reduces the acquisition time per spectrum, allowing us to resolve faster temporal dynamics of the TLSs. The resulting $\Gamma_1(f,t)$ maps for all seven datasets are shown in Extended Data Fig.~\ref{FigS7}d, where $t$ is elapsed wall-clock time. 

Nonideal state preparation and readout can reduce the measured population contrast. We account for these effects through two reference measurements: a ground-state baseline population, $P_0$, and an excited-state baseline population, $P_1$. $P_1$ follows the standard $\pi$ pulse and flux-pulse sequence with a short interaction hold before readout, whereas $P_0$ omits the initial $\pi$ pulse. The excited-state population at an interaction frequency, $f$, and acquisition time, $t$, is then 
\begin{equation}
    P_{\mathrm{s}}(\tau;f,t)
    =
    P_0(f,t)
    +
    \left[P_1(f,t)-P_0(f,t)\right]
    e^{-\Gamma_1(f,t)\tau}.
    \label{eq:tls_survival_probability}
\end{equation}

\begin{table}[!htbp]
    \centering
    \caption{Measurement settings and mean fitted background relaxation rates for the seven TLS spectroscopy datasets with flux-tunable transmons. Measurements use 200--500 shots per frequency and interaction delay. Dataset 1 corresponds to qubit 1; datasets 2 and 3 are separate measurements of qubit 2; datasets 4 and 5 correspond to qubits 3 and 4, respectively; datasets 6 and 7 are separate measurement series of qubit 5. The mean fitted background rate, $\langle\Gamma_{\mathrm{bg}}\rangle$, is calculated over the spectra in each dataset.}
    \label{tab:tls-acquisition}
    \renewcommand{\arraystretch}{1.25}
    \setlength{\tabcolsep}{5pt}
    \resizebox{\textwidth}{!}{%
        \begin{tabular}{clcccccc}
            \hline
            Dataset & Junction type & Frequency band (GHz) & Spacing (MHz) & Interaction delays ($\mu$s) & Duration (h) & Spectra & $\langle\Gamma_{\mathrm{bg}}\rangle$ (kHz) \\
            \hline
            1 & Al$_2$O$_3$ & 4.43--4.93 & 0.7 & 11 delays (15--215) & 47.8 & 241 & 5.7 \\
            2 & Al$_2$O$_3$ & 3.90--4.30 & 0.5 & 25, 60, 100 & 48.1 & 847 & 3.7 \\
            3 & Al$_2$O$_3$ & 3.90--4.30 & 0.5 & 100 & 94.0 & 1688 & 4.4 \\
            4 & SiO$_2$ & 3.90--4.30 & 0.5 & 25, 60, 100 & 48.1 & 847 & 4.6 \\
            5 & SiO$_2$ & 2.03--2.46 & 0.5 & 100 & 92.6 & 1282 & 2.9 \\
            6 & SiO$_2$ & 2.80--3.10 & 0.5 & 50, 200, 450 & 32.5 & 438 & 2.1 \\
            7 & SiO$_2$ & 2.80--3.10 & 0.5 & 50, 200, 450 & 17.4 & 152 & 2.1 \\
            \hline
        \end{tabular}%
    }
\end{table}

We extract TLS properties by modeling each relaxation
spectrum as a sum of Lorentzian resonances and a
frequency-independent
background~\cite{barends2013coherent,Klimov2018fluctuations},
\begin{equation}
    \Gamma_1(f)
    =
    \Gamma_{\mathrm{bg}}
    +
    \sum_{j=1}^{K}
    \frac{H_j}
         {1+4(f-f_j)^2/w_j^2},
    \label{eq:tls_lorentzian_spectrum}
\end{equation}
where $\Gamma_{\mathrm{bg}}$ is the background relaxation rate and $K$ is the number of Lorentzians. Each Lorentzian has a center frequency $f_j$, a full width at half maximum $w_j$, and a peak excess relaxation rate $H_j$. We fit each spectrum independently. 

We fit the background and Lorentzian parameters directly to the measured counts. The groups of measurements consist of the reference measurements $P_0$ and $P_1$ at various frequencies and also the measurements of excited-state population at various qubit frequencies and delay times. For notational convenience, the various parameters distinguishing each measurement group are subsumed into a single index $m$. Within each group, $k_m$ of the $n_m$ shots are assigned to the excited state. We call these excited-state counts reference counts when obtained from the $P_0$ and $P_1$ reference sequences, and survival counts when obtained from the relaxation sequence at an interaction delay $\tau$. The predicted excited-state probability for the survival counts is given by Eq.~\ref{eq:tls_survival_probability}, with $\Gamma_1(f)$ specified by Eq.~\ref{eq:tls_lorentzian_spectrum}.

The measured reference fractions estimate the underlying probabilities $P_0$ and $P_1$ with binomial counting uncertainty. We therefore fit these probabilities jointly with the relaxation spectrum, constrained by the reference measurements. Denoting the predicted excited-state probability for group $m$ by $p_m$, the joint log-likelihood is
\begin{equation}
    \ln\mathcal{L} = \sum_m \left[k_m\ln p_m +(n_m-k_m)\ln(1-p_m)\right],
    \label{eq:tls_count_likelihood}
\end{equation}
where the sum includes both reference and survival measurements. The variable $p_m$ contains the fitted parameters $P_0$, $P_1$, $H_j$, $f_j$, $w_j$, and $\Gamma_{\text{bg}}$, where $p_m = P_0$ or $P_1$ for a group $m$ of reference counts, and $p_m$ is given by Eq. \eqref{eq:tls_survival_probability} for a group $m$ of survival counts.  For each trial set of background and Lorentzian parameters, we maximize this likelihood and fit all the parameters.

We require nonnegative Lorentzian heights and center frequencies within the measured band. The allowed full widths are 1--200~MHz. For each spectrum, the smallest relaxation-rate estimate among the measured frequencies sets the lower bound on the background rate.

Adding peaks may overfit the data by attributing statistical fluctuations to real spectral features. We therefore select the number of Lorentzians using the Bayesian information criterion,
\begin{equation}
    \mathrm{BIC}(K)
    =
    -2\ln\widehat{\mathcal{L}}_K
    +(1+3K)\ln N,
    \label{eq:tls_bic}
\end{equation} 
which balances the improvement in likelihood against the number of fitted spectral parameters. Here, $\widehat{\mathcal{L}}_K$ is the maximized likelihood for $K$ Lorentzians, and $N$ is the number of survival-count groups (equal to the product of the number of frequencies probed and the number of delay times $\tau$). The model contains one background parameter and three parameters per Lorentzian. The number of local $P_0$ and $P_1$ parameters is unchanged between candidate models, so their common contribution to the parameter-count penalty is omitted.

\subsection{Comparative TLS populations in \texorpdfstring{Al$_2$O$_3$}{Al₂O₃} and \texorpdfstring{SiO$_2$}{SiO₂}}

We compare the resolved TLS populations using the fitted resonance heights and linewidths. We model the resonances as arising from incoherent coupling to TLSs whose energy relaxation rates are much larger than that of the qubit~\cite{barends2013coherent}. Within this model, the effective TLS half width, $\gamma_j/(2\pi)$, and inferred qubit--TLS coupling, $g_j/(2\pi)$, are related to the fitted parameters $H_j$ and $w_j$ by the following:
\begin{equation}
    \frac{\gamma_j}{2\pi}=\frac{w_j}{2},
    \qquad
    H_j=\frac{2g_j^2}{\gamma_j},
    \qquad
    \frac{g_j}{2\pi}
    =\sqrt{\frac{H_jw_j}{8\pi}}.
    \label{eq:tls_coupling_linewidth}
\end{equation}
Henceforth each TLS is indexed by the subscript $j$. Here, $g_j$ and $\gamma_j$ are expressed in angular-frequency units, whereas $w_j$ is expressed in linear frequency units.

Within the standard tunneling model, the electric-dipole coupling is
\begin{equation}
    \hbar g_j
    =
    p_{\mathrm{eff}\kern-1pt,\kern1pt j}\,\eta_j \, V_{\mathrm{zpf}}\,,
    \qquad
    p_{\mathrm{eff},j}
    =
    \left|\mathbf{p}_j\cdot\hat{\mathbf{E}}_j\right|
    \frac{\Delta_{0,j}}{E_j}\,.
    \label{eq:tls_dipole_coupling}
\end{equation} 
Here, $\mathbf{p}_j$ is the TLS dipole moment, $\hat{\mathbf{E}}_j$ is the local electric field direction, and $\eta_j=E_{\mathrm{zpf},j}/V_{\mathrm{zpf}}$ is the local electric field per unit volt. The factor $\Delta_{0,j}/E_j$ is the transition matrix element between the two TLS states, where $\Delta_{0,j}$ is the tunneling energy and $E_j=\sqrt{\varepsilon_j^2+\Delta_{0,j}^2}$ is the TLS energy splitting for asymmetry energy $\varepsilon_j$. Dividing $g_j$ by $V_{\mathrm{zpf}}$ removes the qubit voltage scale, leaving a quantity proportional to $p_{\mathrm{eff}\kern-1pt,\kern1pt j}\,\eta_j$. The normalized coupling therefore depends on both the TLS transition dipole and the local electric field per volt.

The qubits span different frequency bands and have different charging energies. In the harmonic approximation, their zero-point voltage is
\begin{equation}
    V_{\mathrm{zpf}}(f)
    =
    \sqrt{\frac{hf}{2C}}
    =
    \frac{h}{e}\sqrt{f\frac{E_C}{h}},
    \label{eq:tls_zero_point_voltage}
\end{equation}
where $C$ is the qubit capacitance and $E_C=e^2/(2C)$. Using the charging energies in Table~\ref{tab:tunable-qubit-params}, we obtain $V_{\mathrm{zpf}}\simeq2.5$--$3.9~\mu$V across the five measured qubits. We evaluate $V_{\mathrm{zpf}}$ at each fitted resonance frequency and normalize the coupling by $V_{\mathrm{zpf}}$ and the peak excess relaxation rate by $V_{\mathrm{zpf}}^2$.

To additionally account for the differences in each qubit's sensitivity to weak resonances, we compare the resolved TLS populations above a common threshold in normalized Lorentzian height, $\widetilde{H}_j=H_j/V_{\mathrm{zpf}}^2(f_j)$. We calculate the fifth percentile of the normalized heights in each dataset and use the largest value as the shared cutoff. Dataset 1 sets this threshold at $H_{\mathrm{cut}}\simeq0.37$~kHz\,$\mu$V$^{-2}$. We choose the fifth percentile as an empirical choice that excludes the lowest-height tail of the dataset that determines the cutoff. We retain TLSs with $\widetilde{H}_j\geq H_{\mathrm{cut}}$ without modifying their fitted parameters or the background.

For each spectrum, the resolved TLS density above a threshold
$\tilde{\Gamma}^c\geq H_{\mathrm{cut}}$ is
\begin{equation}
    \rho(\tilde{\Gamma}^c)
    =
    \frac{1}{\Delta f}
    \sum_j \mathbf{1}\!\left(\widetilde{H}_j\geq \tilde{\Gamma}^c\right),
    \label{eq:tls_resolved_density}
\end{equation}
where $\Delta f$ is the full scanned bandwidth and the indicator function counts resonances satisfying the threshold. Spectra with no resonances above the threshold are included with zero density.

\begin{figure}[!htbp]
    \centering
    \includegraphics[width=0.5\textwidth]{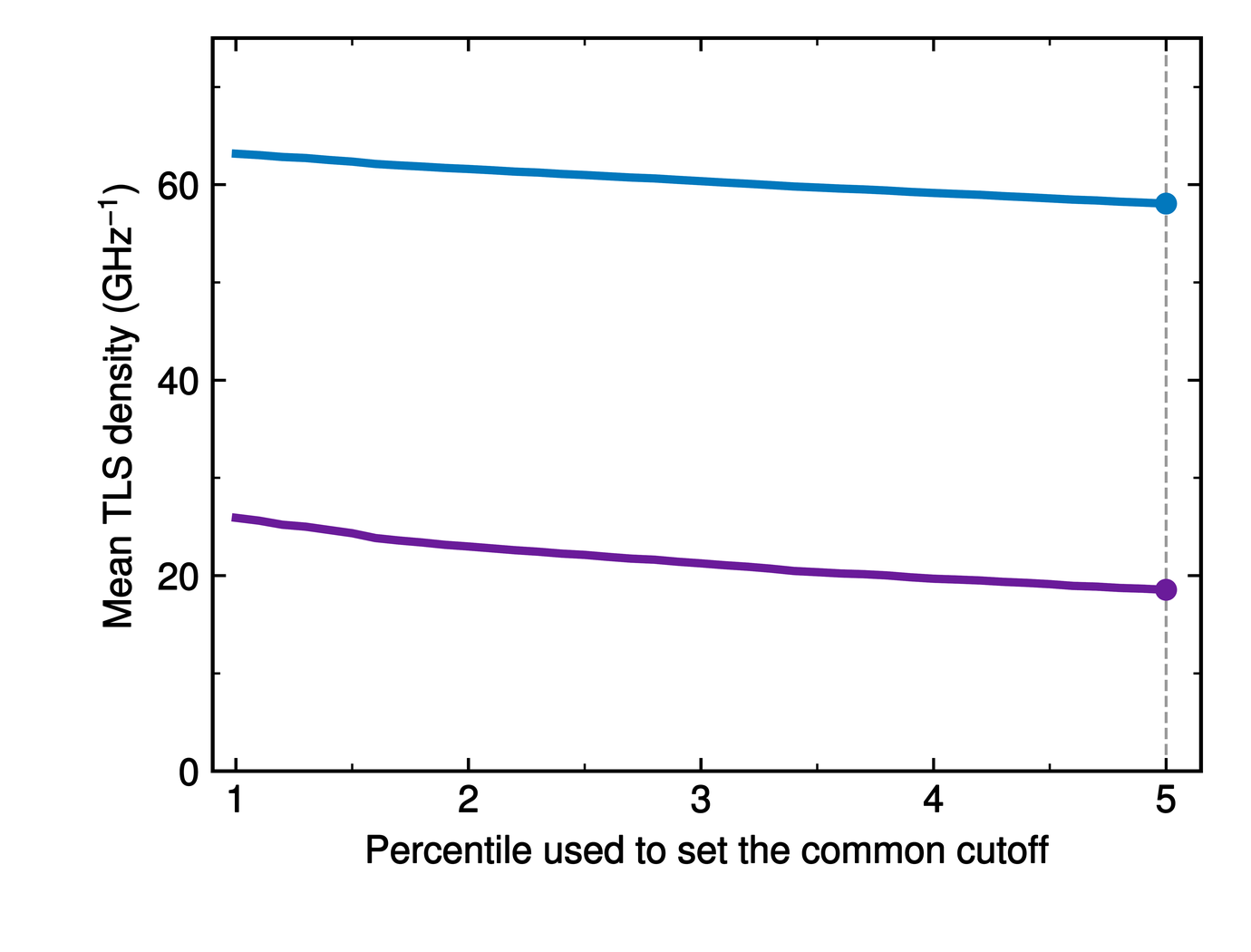}
    \caption{\textbf{Sensitivity of the resolved TLS density to the selection cutoff.}
    Mean resolved TLS density for Al$_2$O$_3$ (blue) and SiO$_2$ (purple) as the percentile used to set the common normalized peak-height cutoff is varied from 1 to 5. At each percentile, the largest dataset-specific percentile of the normalized Lorentzian heights sets the cutoff; dataset 1 sets it throughout this range. The dashed line marks the fifth percentile used in the main analysis.
    }
    \label{FigS8}
\end{figure}

We combine the measurements with equal weight per qubit within each junction type, averaging spectra within each dataset. The density distributions in Fig.~3b of the main text are evaluated at $H_{\mathrm{cut}}$. To assess the sensitivity to the choice of cutoff, we vary the percentile from 1 to 5 and repeat the comparison. The mean resolved TLS density remains lower for SiO$_2$ throughout this range (Extended Data Fig.~\ref{FigS8}).

To compare the coupling and linewidth distributions across datasets with different numbers of spectra and scanned bandwidths, we express the histograms in Fig.~3c of the main text as mean TLS densities per logarithmic interval. For each dataset, we count the retained resonance observations in logarithmically spaced bins and divide the bin counts by the number of spectra, scanned bandwidth and logarithmic bin width. The resulting histograms have units of GHz$^{-1}$\,dex$^{-1}$ and are combined using the same qubit weights as in the density comparison. 

Fits at the lower linewidth bound are excluded from both distributions and their summary statistics because their linewidths, and hence inferred couplings, are constrained by the fitting bound. We identify these fits using $\gamma_j/(2\pi)\leq0.5001$~MHz, allowing a small numerical tolerance around the 0.5~MHz bound. We include these fits in the density comparisons when they satisfy the Lorentzian-height threshold. Figure~3d of the main text shows the mean of $\rho(\tilde{\Gamma}^c)$ as the normalized Lorentzian-height threshold is increased, using the same averaging over spectra and qubits.

Excluding linewidth-boundary fits from the density analyses, while keeping the Lorentzian-height cutoff and qubit weights unchanged, changes the overall Al$_2$O$_3$/SiO$_2$ mean density ratio from 3.13 to 3.08. At normalized Lorentzian-height thresholds of 1 and 2~\unit{\kilo\hertz\per\micro\volt\squared}, the ratios change from 8.22 and 15.79 to 7.73 and 13.65, respectively. Table~\ref{tab:tls-population-summary} summarizes the mean resolved TLS density, normalized coupling and effective half-width for each qubit and for the combined distributions of each junction type.

\begin{table}[htbp]
    \centering
    \caption{Resolved TLS populations in flux-tunable transmons.
    Mean resolved TLS density, coupling and effective half-width for each qubit and for the combined distributions
    of each junction type. The analysis uses the same selection
    criteria and weights as Fig.~3 of the main text, with a common
    normalized Lorentzian-height cutoff of
    $H_{\mathrm{cut}}\simeq0.37$~kHz\,$\mu$V$^{-2}$.
    Fits at the lower linewidth bound are retained in the density
    calculation but excluded from the normalized coupling and effective half-width
    statistics. Qubit numbering follows
   Table~\ref{tab:tunable-qubit-params}.
    }
    \label{tab:tls-population-summary}
    \small
    \renewcommand{\arraystretch}{1.25}
    \setlength{\tabcolsep}{8pt}
    \begin{tabular}{clccc}
        \hline
        Qubit & Junction type & TLS density
        & Normalized coupling & Effective half-width \\
        & & (GHz$^{-1}$)
        & (kHz\,$\mu$V$^{-1}$) & (MHz) \\
        \hline
        1 & Al$_2$O$_3$ & 69.5 & 17.3 & 4.5 \\
        2 & Al$_2$O$_3$ & 46.7 & 16.9 & 4.9 \\
        3 & SiO$_2$     & 17.4 & 28.5 & 14.2 \\
        4 & SiO$_2$     & 21.3 & 19.5 & 8.7 \\
        5 & SiO$_2$     & 16.9 & 10.8 & 2.5 \\
        \hline
        \multicolumn{2}{l}{Al$_2$O$_3$, combined}
            & 58.1 & 17.1 & 4.7 \\
        \multicolumn{2}{l}{SiO$_2$, combined}
            & 18.6 & 19.8 & 8.6 \\
        \hline
    \end{tabular}
\end{table}

\FloatBarrier \subsection{Witness-qubit coherence and junction deposition conditions}

The chips used for flux-tunable TLS spectroscopy also contain adjacent fixed-frequency transmons, which serve as witness qubits for assessing fabrication quality. Witness qubits on the chips containing SiO$_2$ flux-tunable qubits 3 and 4 exhibit $T_{2\mathrm{E}}/T_1=0.1$--$0.6$, whereas those on the chip containing qubit 5 exhibit $T_{2\mathrm{E}}/T_1\simeq1.2$. Witness qubits on the Al$_2$O$_3$ chip containing flux-tunable qubits 1 and 2 exhibit $T_{2\mathrm{E}}/T_1\simeq0.2$. These measurements provide additional context for comparing TLS properties across fabrication runs.

\begin{figure}[!htbp]
    \centering
    \includegraphics[width=\textwidth]{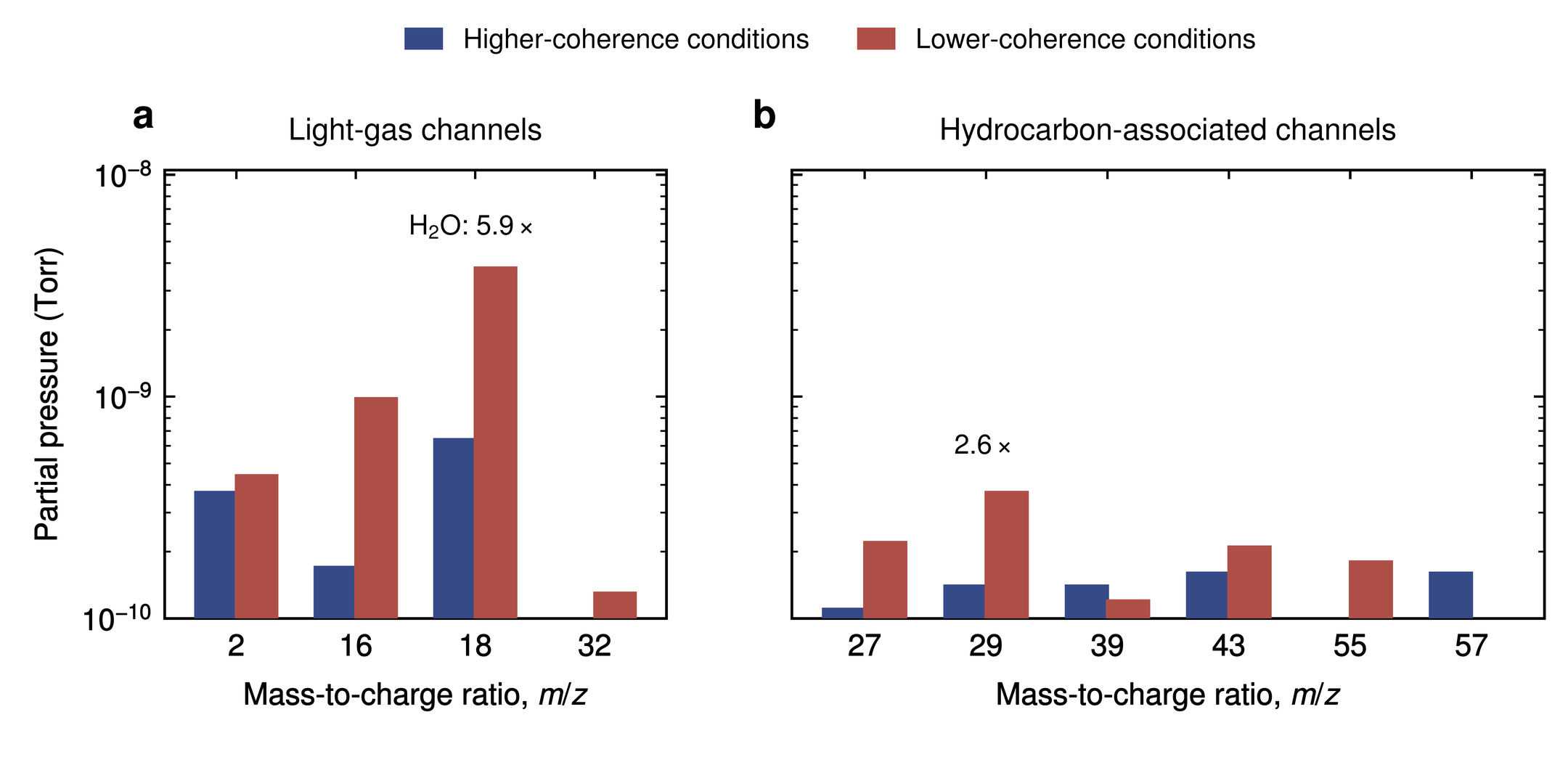}
    \caption{\textbf{Representative residual-gas conditions during junction fabrication.}
    Residual-gas analyzer scans of the Plassys deposition chamber
    under conditions representative of higher (blue) and lower
    (red) witness-qubit coherence.
    (a) Light-gas channels, showing an approximately 6-fold
    difference in the water-associated signal at $m/z=18$.
    (b) Hydrocarbon-associated channels, showing a 2.6-fold
    difference at $m/z=29$.
    }
    \label{FigS9}
\end{figure}

Variations in the residual-gas environment during junction deposition may contribute to these differences in qubit coherence. Extended Data Fig.~\ref{FigS9} compares residual-gas analyzer (RGA) scans of the Plassys deposition chamber under the conditions representative of higher and lower witness-qubit coherence. These scans were obtained separately from the fabrication runs of the qubits studied here. The scan representative of lower coherence shows an approximately sixfold higher water-associated signal at mass-to-charge ratio $m/z=18$ and a 2.6-fold higher hydrocarbon-associated signal at $m/z=29$. Together, the witness-qubit measurements and representative RGA scans suggest a possible contribution to fabrication variability from the background pressure in the deposition chamber, consistent with the sensitivity of transmon coherence to junction-deposition conditions~\cite{High_fidelity2026, Bland2025}.

\FloatBarrier \subsection{TLS collision probability}
To compare how the TLS landscapes of Al$_2$O$_3$ and SiO$_2$ junctions evolve in flux-tunable qubits, we evaluate the following metric: at any given time consider the frequencies where the normalized excess relaxation rate is below a threshold $\tilde\Gamma_c$ and calculate the probability that the excess relaxation rate at a selected frequency has risen above the threshold within a time $\tau$. We call this event a TLS collision for the sake of this metric. An optimal qubit will minimize the probability of collision for long times. This probability for a given threshold decays exponentially in time and for lower loss thresholds the decay rate increases. For all qubits, the probability of collision will go to unity more quickly for lower thresholds, making qubit performance indistinguishable over long times for smaller $\tilde\Gamma_c$ or higher $T_1$. The analysis uses the Lorentzian fits, normalization, Lorentzian-height cutoff, and qubit weights of the preceding section.

\begin{figure}[!htbp]
    \centering
    \includegraphics[width=\linewidth]{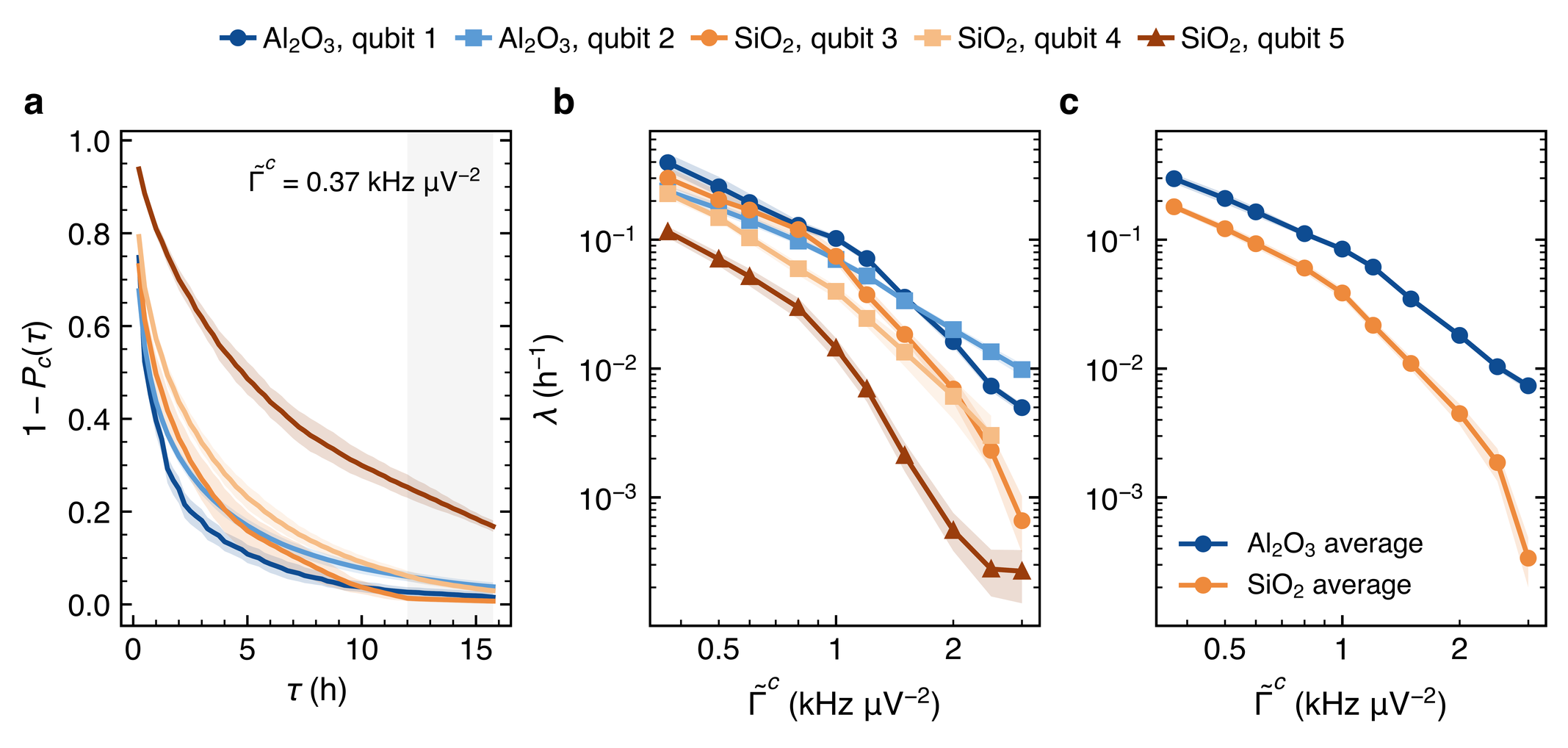}
    \caption{\textbf{TLS collision probability.}
    (a) Probability $S(\tau)=1-P_c(\tau)$ that a frequency free of resolved TLSs remains free for a time $\tau$, for each of the five qubits at the threshold $\tilde{\Gamma}^c=H_{\mathrm{cut}}\simeq0.37$~kHz\,$\mu$V$^{-2}$. The gray region lies outside the 12~h window used to fit the collision rate.
    (b) Effective collision rate $\lambda$ of each qubit versus threshold.
    (c) Effective collision rate of the two junction types versus threshold, obtained from the survival probabilities averaged over the qubits of each type. Shaded bands are 16th--84th percentile bootstrap intervals. Qubits 2 and 5 each combine two datasets (Table~\ref{tab:tls-collision-rates}).
    }
    \label{FigS10}
\end{figure}

For each time slice, acquired at time $t$, we retain the resonances with $\widetilde{H}_j\geq H_{\mathrm{cut}}$ and evaluate their normalized excess relaxation rate on the measured frequency grid,
\begin{equation}
    \widetilde{\Gamma}_{\mathrm{TLS}}(f,t)
    =
    \sum_{j:\,\widetilde{H}_j\geq H_{\mathrm{cut}}}
    \frac{\widetilde{H}_j}
         {1+4(f-f_j)^2/w_j^2},
    \label{eq:tls_coll_excess}
\end{equation}
which is the Lorentzian part of Eq.~\ref{eq:tls_lorentzian_spectrum} normalized by $V_{\mathrm{zpf}}^2$. For a threshold $\tilde{\Gamma}^c\geq H_{\mathrm{cut}}$ common to all datasets, a frequency is in collision with a TLS when $\widetilde{\Gamma}_{\mathrm{TLS}}(f,t)>\tilde{\Gamma}^c$,
\begin{equation}
    C(t,f)
    =
    \mathbf{1}\!\left(\widetilde{\Gamma}_{\mathrm{TLS}}(f,t)>\tilde{\Gamma}^c\right).
    \label{eq:tls_coll_indicator}
\end{equation}
Spectra are placed on a uniform time grid with spacing $\Delta t$, the median interval between time slices; a grid point without a spectrum is assigned the preceding one. A frequency that is not in collision at time step $c$ survives $L$ further steps if
\begin{equation}
    s_{c,f}(L)
    =
    \prod_{k=1}^{L}\left[1-C(c+k,f)\right]
    \label{eq:tls_coll_survival}
\end{equation}
equals one. The survival probability after a time $\tau=L\Delta t$ is the average of $s_{c,f}(L)$ over the frequencies that are free of collisions at the starting step, $B(c)=\{f: C(c,f)=0\}$, and over all starting steps,
\begin{equation}
    S(\tau)
    =
    1-P_c(\tau)
    =
    \frac{1}{|\mathcal{C}_L|}
    \sum_{c\in\mathcal{C}_L}
    \frac{1}{|B(c)|}
    \sum_{f\in B(c)} s_{c,f}(L),
    \label{eq:tls_coll_curve}
\end{equation}
where $\mathcal{C}_L$ contains the starting steps followed by at least $L$ further steps and $P_c$ is the collision probability. We report one survival probability per qubit per threshold. As stated previously, datasets 2 and 3 are separate measurements of one Al$_2$O$_3$ qubit, and datasets 6 and 7 of one SiO$_2$ qubit; for these qubits $\mathcal{C}_L$ contains the starting steps of both datasets, and a starting step is followed only within its own dataset, so that no survival interval spans the time between two measurements. We evaluate $S(\tau)$ in steps of 0.25~h up to 16~h. Extended Data Fig.~\ref{FigS10}a shows the survival probabilities at the lowest threshold, $\tilde{\Gamma}^c=H_{\mathrm{cut}}\simeq0.37$~kHz\,$\mu$V$^{-2}$.

We summarize each survival probability with an effective collision rate $\lambda$, obtained from a least-squares fit of $S(\tau)=Ae^{-\lambda\tau}$ over $\tau\leq12$~h. We consider decay rates below $10^{-3}$~h$^{-1}$ unresolved as no exponential decay in the survival probability is discernible at those rates for the timescales considered. As expected, the collision rate decreases as the threshold is raised, because fewer TLSs are strong enough to cross it (Extended Data Fig.~\ref{FigS10}b). At the lowest threshold the collision rates of four of the five qubits lie within a factor of two of one another, while qubit 5 has the lowest collision rate at every threshold. To compare junction types, we average the survival probabilities of the qubits of each type with equal weights and fit the averaged curves to obtain the effective collision rates shown in Extended Data Fig.~\ref{FigS10}c. Confidence intervals are 16th--84th percentile intervals (corresponding to 1$\sigma$ for normal distributions) of a block bootstrap, in which the starting steps of each qubit are divided into 4~h blocks that are resampled with replacement 500 times.

On average, qubits with SiO$_2$ junctions have a lower collision rate than qubits with Al$_2$O$_3$ junctions at every threshold (Table~\ref{tab:tls-collision-rates}), and the difference widens as the threshold is raised: the ratio of the collision rates of the two junction types is $\lambda_{\rm{Al}_2\rm{O}_3}/\lambda_{\rm{SiO}_2} = 1.7_{-0.2}^{+0.2}$, $2.2_{-0.2}^{+0.2}$ and $4.0_{-0.7}^{+1.0}$ at $\tilde{\Gamma}^c=0.37$, 1 and 2~kHz\,$\mu$V$^{-2}$, respectively. The individual qubits overlap at the two lower thresholds, where qubit 3 (SiO$_2$) has a higher collision rate than qubit 2 (Al$_2$O$_3$). When any one qubit is left out, the ratio remains above one, ranging over 1.2--2.2, 1.5--3.3 and 2.8--5.5 at the three thresholds; at the lowest threshold the difference is therefore modest and depends mainly on qubit 5, whereas for strong TLSs the difference is well-represented by any of the SiO$_{2}$ junction qubits. For datasets 2 and 4, which were acquired simultaneously over the same frequency band,  $\lambda_{\rm{Al}_2\rm{O}_3}/\lambda_{\rm{SiO}_2} = 1.4 \pm 0.3$ , $1.1_{-0.2}^{+0.1}$, and $2.2_{-0.4}^{+0.6}$ at the same thresholds.

\begin{table}[!htbp]
    \centering
    \caption{
    Effective TLS collision rate $\lambda$ of the five qubits and
    of the two junction types at three values of the threshold
    $\tilde{\Gamma}^c$, given in kHz\,$\mu$V$^{-2}$; the lowest,
    0.37~kHz\,$\mu$V$^{-2}$, is the cutoff $H_{\mathrm{cut}}$.
    Datasets are numbered as in Table~\ref{tab:tls-acquisition}.
    Uncertainties are 68\% confidence intervals.
    }
    \label{tab:tls-collision-rates}
    \renewcommand{\arraystretch}{1.4}
    \setlength{\tabcolsep}{8pt}
    \begin{tabular}{clc|ccc}
        \hline
        & & & \multicolumn{3}{c}{Collision rate $\lambda$ (h$^{-1}$)} \\
        Qubit & Junction type & Datasets   
        & $\tilde{\Gamma}^c=0.37$
        & $\tilde{\Gamma}^c=1$
        & $\tilde{\Gamma}^c=2$ \\
        \hline
        1 & Al$_2$O$_3$ & 1
          & $0.40_{-0.06}^{+0.07}$ & $0.102_{-0.006}^{+0.006}$ & $0.0162_{-0.0016}^{+0.0014}$ \\
        2 & Al$_2$O$_3$ & 2, 3
          & $0.24_{-0.02}^{+0.02}$ & $0.070_{-0.004}^{+0.004}$ & $0.0201_{-0.0013}^{+0.0015}$ \\
        3 & SiO$_2$ & 4
          & $0.30_{-0.04}^{+0.07}$ & $0.074_{-0.009}^{+0.010}$ & $0.0069_{-0.0015}^{+0.0017}$ \\
        4 & SiO$_2$ & 5
          & $0.23_{-0.02}^{+0.02}$ & $0.040_{-0.005}^{+0.004}$ & $0.0061_{-0.0021}^{+0.0022}$ \\
        5 & SiO$_2$ & 6, 7
          & $0.12_{-0.01}^{+0.01}$ & $0.014_{-0.003}^{+0.003}$ & $<10^{-3}$ \\
        \hline
        \multicolumn{3}{l|}{Al$_2$O$_3$, average of qubits}
          & $0.30_{-0.02}^{+0.03}$ & $0.085_{-0.003}^{+0.004}$ & $0.0181_{-0.0010}^{+0.0010}$ \\
        \multicolumn{3}{l|}{SiO$_2$, average of qubits}
          & $0.18_{-0.01}^{+0.01}$ & $0.039_{-0.003}^{+0.003}$ & $0.0045_{-0.0008}^{+0.0009}$ \\
        \hline
    \end{tabular}
\end{table}

\FloatBarrier

\section{TLS Spectroscopy with Fixed-Frequency Transmons}

\begin{figure}[H]
   \centering
  \includegraphics[width=0.7\textwidth]{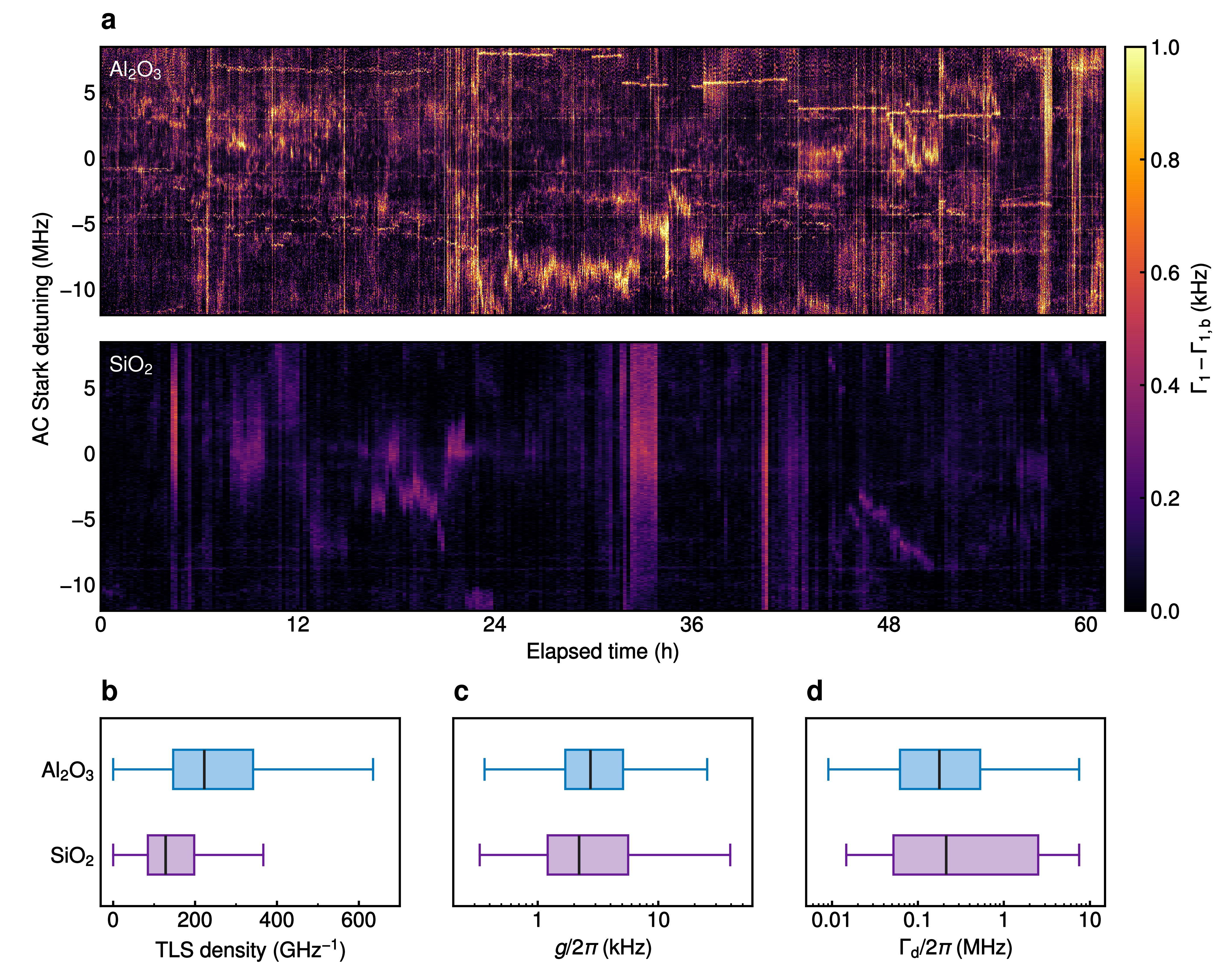}
  \caption{\textbf{AC Stark Shift Spectroscopy on Fixed-Frequency Transmons}: (a) $\Gamma_1 - \Gamma_{1, \text{b}}$ repeatedly measured over frequency (20 MHz) and time (61 hours) where $\Gamma_1$ is estimated from a fixed delay time measurement and $\Gamma_{1, \text{b}}$ is the frequency-dependent background. Al$_{2}$O$_{3}$ junction (top) and SiO$_{2}$ junction (bottom) share a color bar and show different features. (b) -- (d) TLS statistics across six separate measurements (three of Al$_{2}$O$_{3}$ and three of SiO$_{2}$). The mean values are: (b) TLS density of 246 TLS/GHz in Al$_{2}$O$_{3}$ junctions and 151 TLS/GHz in SiO$_{2}$ junctions, (c) coupling strength $g/(2\pi)$ of 3.8 kHz for Al$_{2}$O$_{3}$ junctions and 5.8 kHz for SiO$_{2}$ junctions, (d) linewidth ($\Gamma_d/(2\pi)$) of 0.51 MHz for Al$_{2}$O$_{3}$ junctions and 1.7 MHz for SiO$_{2}$ junctions.
  }
   \label{FigS11}
\end{figure}

We perform TLS swap spectroscopy on six fixed-frequency transmons, three with Al$_2$O$_3$ junctions and three with SiO$_2$ junctions (Extended Data Fig.~\ref{FigS11}a). TLS spectroscopy is performed by applying an AC Stark shift pulse to tune the qubit frequency and repeatedly measuring the qubit’s excited state population after a fixed delay time, allowing us to probe a 15-50 MHz bandwidth around the qubit frequency. We observe dips in the qubit population corresponding to individual TLSs that spectrally diffuse over minutes or hours. These TLSs occasionally collide with the resonant frequency of the qubit, leading to large increases in qubit relaxation and dephasing \cite{yang_real-time_2026, carroll2022dynamics, Klimov2018fluctuations, berritta2026adaptive}. In fixed-frequency transmons, TLS swap spectroscopy is sensitive to TLSs with narrower linewidths and lower coupling strengths than in the flux-tunable transmon experiments, due to a finer frequency spacing (0.05~MHz, compared with 0.5--0.7~MHz in the flux-tunable measurements) and longer qubit lifetimes. We observe fewer strongly coupled TLSs in fixed-frequency transmons with SiO$_{2}$ junctions compared to Al$_{2}$O$_{3}$ junctions, with mean TLS densities of 151 TLS/GHz and 246 TLS/GHz, respectively (Extended Data Fig.~\ref{FigS11}b). The mean TLS linewidths in devices with SiO$_2$ and Al$_2$O$_3$ junctions are 1.7~MHz and 0.51~MHz, respectively. The mean coupling strengths are 5.8~kHz and 3.8~kHz, respectively (Extended Data Fig.~\ref{FigS11}c, d). The lower TLS density in SiO$_2$ junction qubits is consistent with their greater temporal stability observed in the measurements presented in the main text.

\section{Device-Resolved Cumulative Distribution Function}

\begin{figure}[H]
  \centering
  \includegraphics[width=\textwidth]{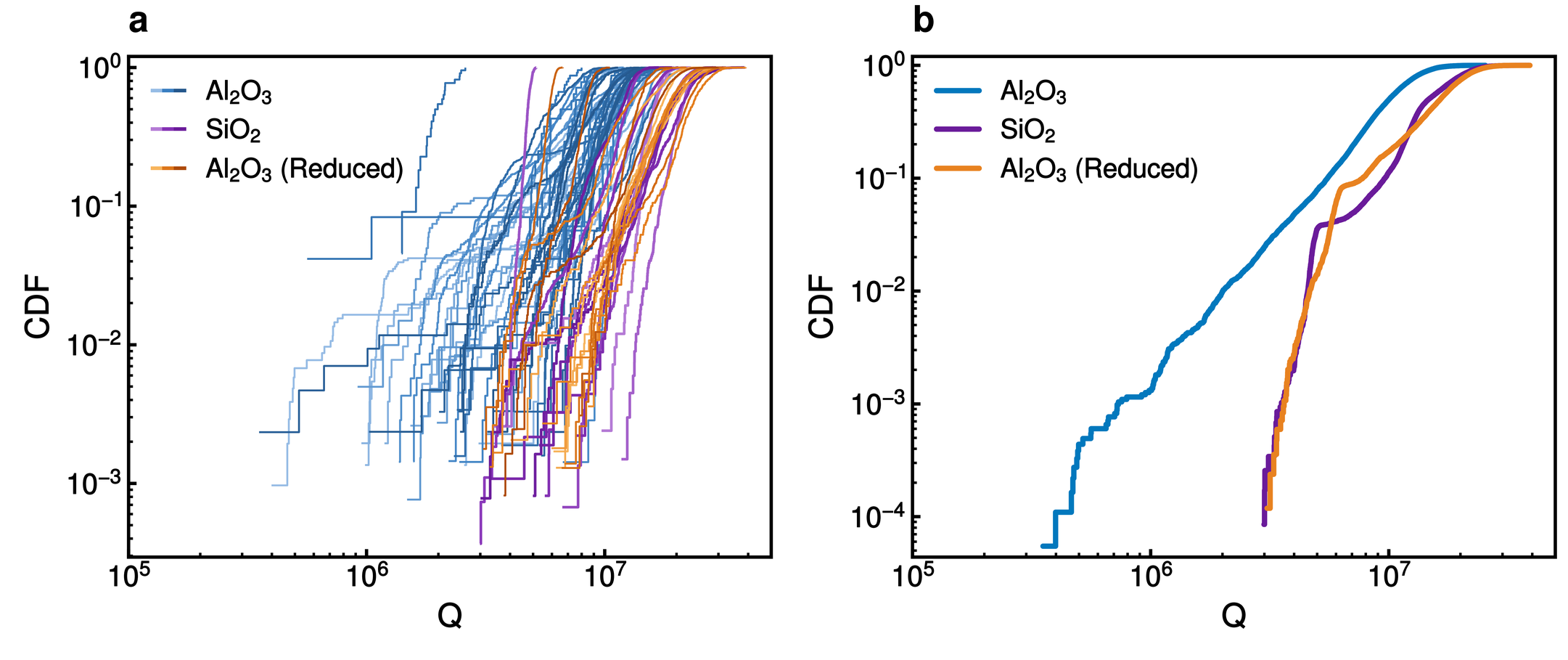}
  \caption{\textbf{Cumulative Distribution Function of Fixed-Frequency Transmons}: (a) Device-resolved cumulative distribution functions (CDF) of quality factors measured repeatedly over time for 51 Al$_2$O$_{3}$ junction transmons (blue), 12 SiO$_2$ junction transmons (purple), and 14 reduced-Al$_2$O$_{3}$ junction transmons (orange)~\cite{High_fidelity2026}. The SiO$_2$ junction and reduced-Al$_2$O$_{3}$ junction qubits display no measured quality factors less than $2.99 \times 10^6$ and $3.08 \times 10^6$, respectively. (b) Collective CDFs of quality factors for the same sets of transmons.
  }
   \label{FigS12}
\end{figure}

We compare the cumulative distribution function (CDF) of quality factors over time for each individual device; there are 12 qubits with SiO$_{2}$ junctions from this work and 51 qubits with Al$_{2}$O$_{3}$ junctions from Ref.~\cite{Bland2025} (Extended Data Fig.~\ref{FigS12}a, b). The mean across qubits of each qubit's interquartile range divided by its mean quality factor is 23\% for SiO$_2$ junction qubits, compared to 32\% for Al$_{2}$O$_{3}$ junction qubits, suggesting a narrower distribution in the quality factor of SiO$_{2}$ junction qubits. We additionally compare the SiO$_{2}$ junctions with devices fabricated with aluminum and then packaged and placed in the dilution fridge within hours, yielding reduced-Al$_{2}$O$_{3}$~\cite{High_fidelity2026}. The surface aluminum oxide on the reduced-Al$_{2}$O$_{3}$ junction leads is estimated to be $\sim 2$~nm based on the measured oxidation kinetics in  atmosphere~\cite{Hedrick2026}, compared to $\sim 3$~nm for devices exposed to atmosphere for more than 24 hours~\cite{Bland2025,Hedrick2026}. The long tail distribution of low quality factors is also suppressed, indicating that the Al$_{2}$O$_{3}$ is indeed responsible for the low $Q$ ($< 3 \times 10^6$) excursions. The combined CDF is similar to that of the SiO$_{2}$ junctions, with a factor of 1.5 higher weight in the $4 \times 10^6$ to $10^7$ quality factor range. However, these devices are not air-stable, while the SiO$_{2}$-based junctions are stable in ambient. 

\section{Fridge Wiring and Device Packaging}

\begin{figure}[!htbp]
   \centering
  \includegraphics[width=0.8\textwidth]{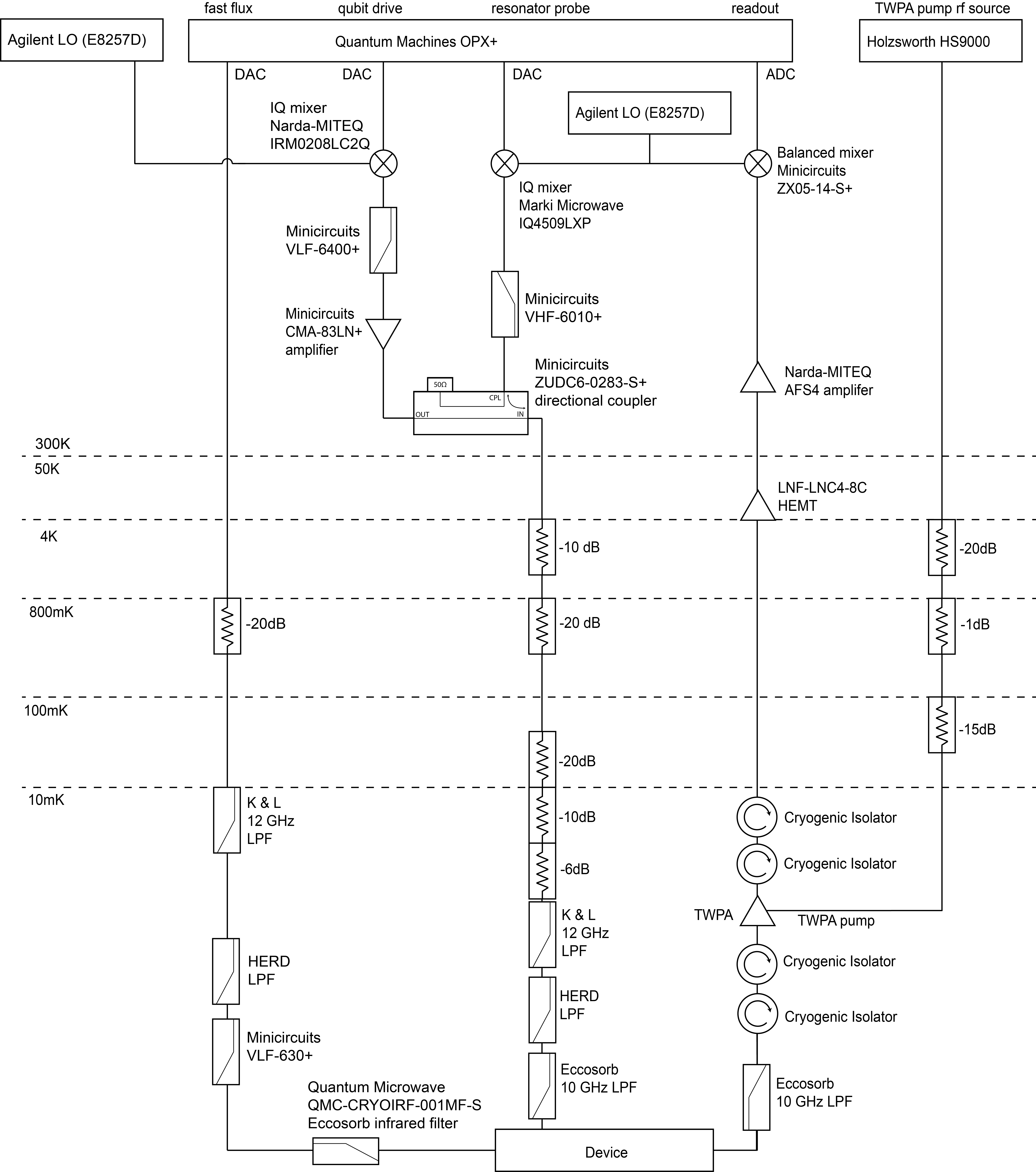} 
  \caption{\textbf{Wiring Diagram for Dilution Refrigerator and OPX+ Measurement Schematic for Flux-Tunable Transmons}: Wiring diagram for the dilution refrigerator and schematic of room-temperature electronics used for OPX measurements.
  }
   \label{FigS13}
\end{figure}

\begin{figure}[!htbp]
   \centering
  \includegraphics[width=0.8\textwidth]{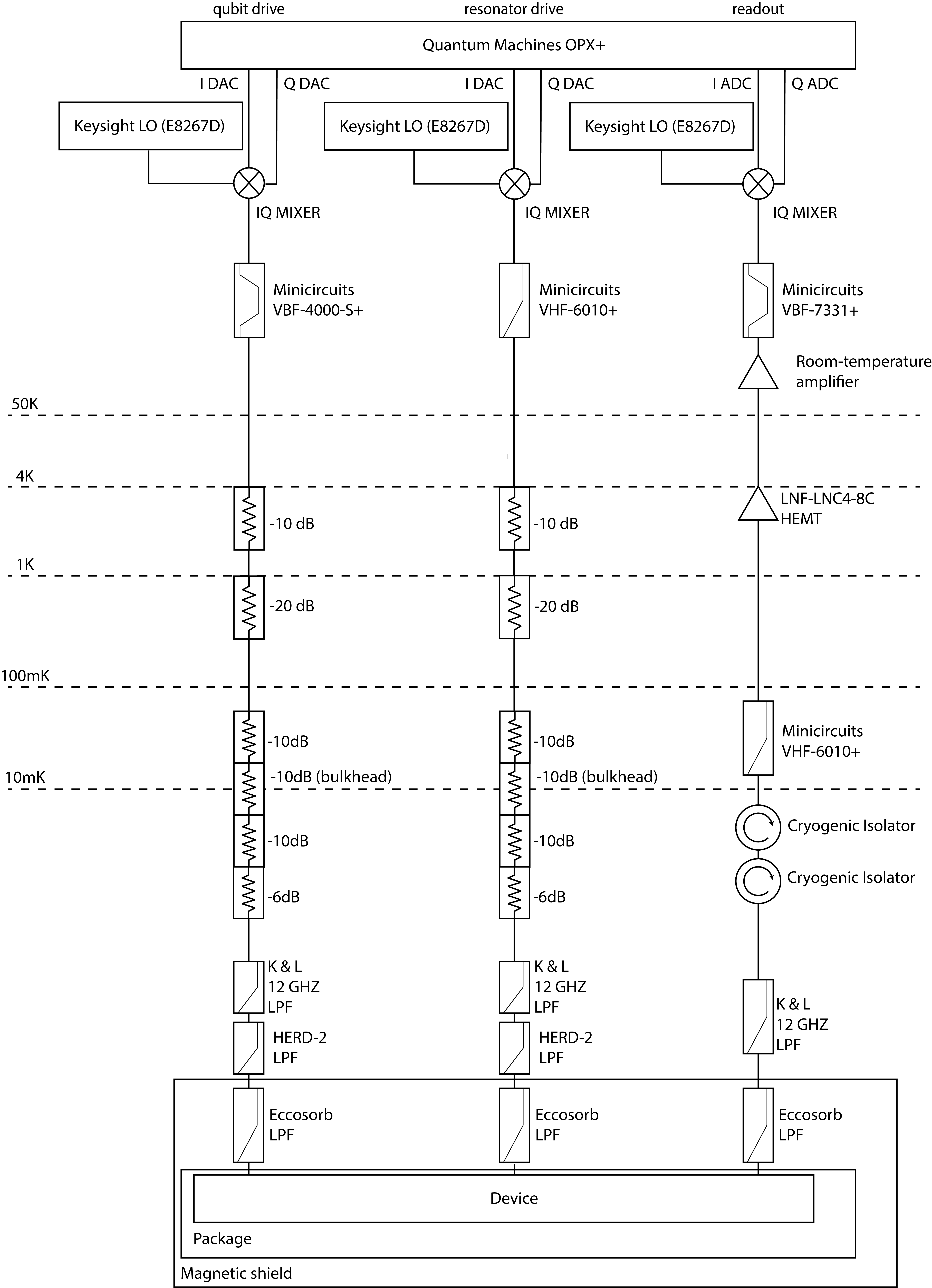} 
  \caption{\textbf{Wiring Diagram for Dilution Refrigerator and OPX+ Measurement Schematic for Fixed-Frequency Transmons}: Wiring diagram for the dilution refrigerator and schematic of room-temperature electronics used for OPX measurements.
  }
   \label{FigS14}
\end{figure}

The flux-tunable and fixed-frequency transmons were measured in BlueFors XLD400 and LD400 dilution fridges with the wiring shown in Extended Data Fig.~\ref{FigS13} and Extended Data Fig.~\ref{FigS14}, respectively. The input lines to the qubit feedline and the qubit drive line are identical, with 66~dB of manual attenuation. The flux-tunable transmons additionally have flux lines with wiring shown in Extended Data Fig.~\ref{FigS13}.

Qubit time domain measurements and TLS spectroscopy measurements are conducted primarily with a Quantum Machines Operator X+ (OPX+). The Al$_2$O$_3$ flux-tunable transmon labeled qubit 2 in Table~\ref{tab:tunable-qubit-params} was measured using a Xilinx ZCU216 RFSoC board running the Quantum Instrumentation Control Kit (QICK)~\cite{stefanazzi_qick_2022}. For measurements conducted with the OPX+, the room-temperature wiring is shown in Extended Data Fig.~\ref{FigS13} and Extended Data Fig.~\ref{FigS14}, where two LOs are used to up-convert and down-convert the signal.

\begin{figure}[!htbp]
   \centering
  \includegraphics[width=0.8\textwidth]{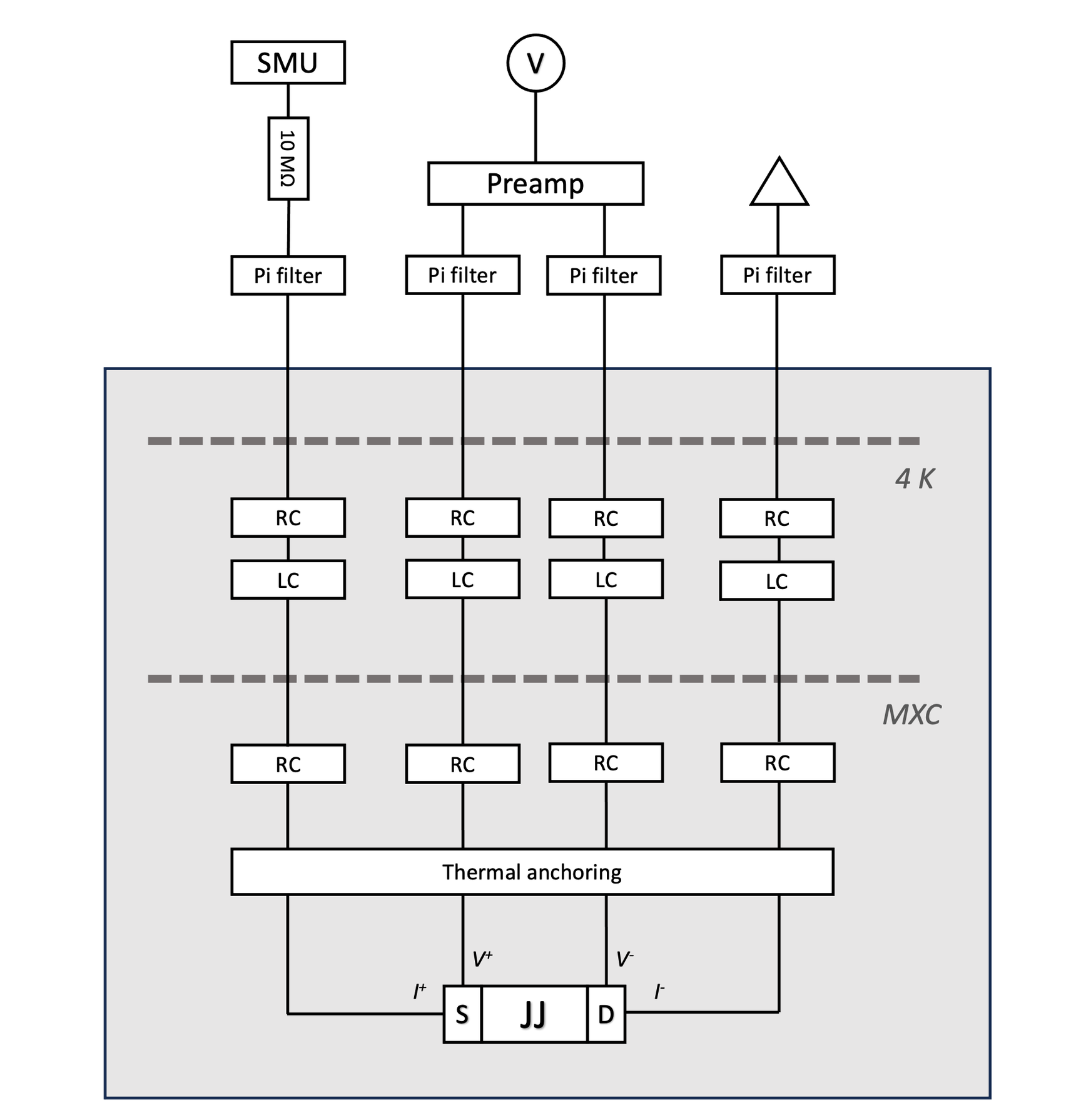} 
  \caption{\textbf{Wiring Diagram for DC transport measurements}: Wiring Diagram for DC transport measurements in a dilution fridge.}
   \label{FigS15}
\end{figure}

DC transport measurements were performed using the fridge wiring shown in Extended Data Fig.~\ref{FigS15}. For four-probe measurements, current is sourced with a Keysight B2902B source-measure unit (SMU) in series with a 10 M$\Omega$ ballast resistor. The potential drop across the junction is first amplified by a Stanford Research Systems SR560 voltage preamplifier and then measured with a Keithley 2182A nanovoltmeter. Each of the four lines passes through a series of passive low-pass filters at successive temperature stages to reject high-frequency noise and thermalize incoming electrons. At room temperature, each line passes through a Crystek CLPFL-0004-BNC low-pass pi filter. At the 4~K stage, it then passes through a Gateway Quantum Electronics GQE-LPF-T filter, which combines two-stage RC and pi filtering. Further, a set of custom RC filters built by NordCryo is mounted at the mixing chamber. Before reaching the device, the NbTi twisted-pair loom is wrapped around a mounting post on the mixing chamber plate for thermal anchoring.

\end{document}